\pdfoutput=1
\documentclass[nopreprintline]{elsarticle}

\usepackage[utf8]{inputenc}

\usepackage{a4wide}
\usepackage{multicol}
\usepackage{xcolor}
\usepackage{float}
\usepackage{enumitem}
\usepackage{booktabs}
\usepackage{array}
\usepackage{longtable}
\usepackage{needspace}
\usepackage{adjustbox}
\usepackage{amsmath}
\usepackage{mathtools}
\usepackage{amssymb}
\usepackage{amsthm}
\usepackage{bm}

\DeclarePairedDelimiter{\abs}{|}{|}
\DeclarePairedDelimiter{\norm}{\lVert}{\rVert}

\renewcommand{\vec}[1]{\bm{#1}}

\newcommand{\Id}{\mathrm{I}}
\newcommand{\gpc}{g_{\mathrm{p \to c}}}

\usepackage{graphicx}
\usepackage{subcaption}
\graphicspath{{images/}}

\usepackage{tikz}
\usetikzlibrary{arrows.meta,positioning}

\usepackage[hidelinks, pdfstartview = FitB]{hyperref}
\usepackage[nameinlink]{cleveref}
\crefformat{appendix}{#2#1#3}
\Crefformat{appendix}{#2#1#3}
\crefformat{subappendix}{#2#1#3}
\Crefformat{subappendix}{#2#1#3}
\crefformat{subsubappendix}{#2#1#3}
\Crefformat{subsubappendix}{#2#1#3}
\crefmultiformat{appendix}{#2#1#3}{ and~#2#1#3}{, #2#1#3}{ and~#2#1#3}
\crefmultiformat{subappendix}{#2#1#3}{ and~#2#1#3}{, #2#1#3}{ and~#2#1#3}

\begin{document}

\begin{frontmatter}

\title{Parent grain reconstruction by energy minimisation}

\author[TUBAF]{Ralf Hielscher}

\affiliation[TUBAF]{
  organization={Institute of Applied Analysis, TU Bergakademie Freiberg},
  country={Germany}
}

\begin{abstract}
We formulate parent grain reconstruction from electron backscatter diffraction (EBSD) maps
as an optimisation problem. We propose two energy functionals that measure how well a
parent microstructure explains the measured child map and how plausible it is in itself.
The neighbour energy chooses among the parent orientations that each child grain admits.
It favours agreement along shared boundaries and lets the orientation turn gradually. The
region energy fits one orientation per region and balances the misfit of its child grains
against the length of its boundary. Where parents contain annealing twins, it first finds
each grain together with its twins and then separates them. Both energies favour twin
boundaries along the trace of the twin plane, and an optional last step refines them pixel
by pixel.

We test both on $249$ maps with a known reference. In $25$ of them, from heating-stage
experiments on bainitic and martensitic steels, the austenite had been mapped on the same
area before it transformed. Another $24$ are public maps of six bainitic or martensitic
steels, cobalt and a titanium alloy, recorded after the transformation. There we hid the
retained parent phase as the reference. The other $200$ simulate laths that grow in
twinned austenite grains.

On average, both energies recover the measured and the simulated parent orientations more
accurately than the variant graph method, an established approach that clusters candidate
parent orientations. The neighbour energy is also ahead of this method on every material with a hidden
parent phase. It takes only seconds on maps with tens of thousands of child grains
and is our recommended starting point. The pixel step improves both reconstructions further
where the parent grains are twinned.
\end{abstract}

\begin{keyword}
  EBSD \sep parent grain reconstruction \sep martensite \sep bainite \sep
  annealing twins \sep energy minimisation \sep mean field annealing
\end{keyword}

\end{frontmatter}

\setlength{\columnsep}{2em}

\section{Introduction}
\label{sec:introduction}

Many metals change their crystal structure on cooling. In steels austenite
transforms to martensite or bainite, in titanium alloys $\beta$ to $\alpha$,
and in cobalt the cubic phase to the hexagonal one. The size and texture of the
parent grains help relate the heat treatment to the transformed microstructure,
but an EBSD map taken afterwards records mostly or only the child phase.
To reconstruct the parent grain
structure means to assign to every point of this child map the
orientation of the parent crystal it formed from, and with it the parent
grains, their boundaries and, where they occur, their annealing twins.

The child map does not determine this assignment. The orientation
relationship leaves each child grain a finite set of candidate parent
orientations, $24$ under the Kurdjumov--Sachs relationship, and every
choice among them fits the measured orientations: a reconstruction that
gives each child grain a parent of its own has no misfit at all. What
decides is an assumption about the parent microstructure, for example how
far the orientation may turn within a parent grain, or how much boundary
is needed to separate two of them.

\begin{figure}[htbp]
  \centering
  \includegraphics[width=\textwidth]{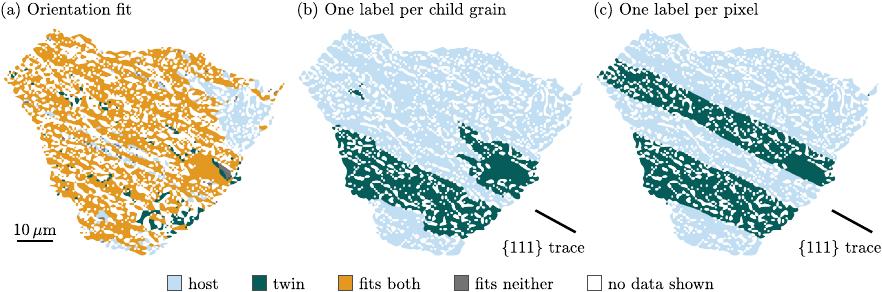}
  \caption{Two twin bands in one reconstructed austenite family
    (MTEX martensite map, \texttt{mtexdata martensite}). \emph{(a)}~Measured
    child orientations within $5^{\circ}$ of a variant of the host only
    (light blue), the twin only (teal), both (ochre), or neither (grey).
    \emph{(b)}~With one assignment per child grain (R), only the right end of the
    upper band is left. \emph{(c)}~With one assignment per pixel (R+), the band
    crosses the grain along the predicted $\{111\}$ trace. The black
    segments in (b) and (c) give the same trace direction. White denotes
    pixels without a measured child orientation in this family (a) or
    without a displayed assignment (b, c). The parent boundaries are inferred. All
    outlines are smoothed by less than a pixel.}
  \label{fig:ambiguity}
\end{figure}

Annealing twins show how much depends on such an assumption. A twin and
its host can give rise to the same child orientations
(\cref{sec:geometry}), so that the child map admits different positions
for their boundary. \Cref{fig:ambiguity} shows two parallel twin bands in a
martensite map. If each child grain takes one parent, most of the upper band
goes to the host. If the boundary may pass through child grains, the band
crosses the whole parent grain, and its edges follow the trace of the twin
plane. Of the $1263$ pixels that change sides, $1177$ fit both the host and the
twin within $5^{\circ}$, and their median misfit falls only from $2.4^{\circ}$ to $1.6^{\circ}$.
Both results are within the scatter of the orientations.
What favours the straight band is that coherent twin boundaries lie on the
twin plane.

A reconstruction thus answers three questions, and we ask of each how far the child map can answer it.
\begin{enumerate}
\item \emph{The family.} Which parent grain does a child grain come from, if we count a parent and its twins as one?
\item \emph{Host or twin.} Does it come from the parent itself or from one of its twins?
\item \emph{The boundary.} Where does the boundary between the two run?
\end{enumerate}
Each question rests on less evidence than the one before. Neighbouring child grains of different variants usually settle the
family. Host and twin differ only in those variants that they do not share. Where a child grain fits
both, only its neighbours and the direction of the boundary remain.

Existing methods make such assumptions as well. Early work determined the
parent orientation from several variants of one parent
\cite{HumbertGey2002Parent,Glavicic2003Automated}. Later methods fit it locally by least
squares \cite{Miyamoto2010Mapping}, or find the child grains of a common parent by growth from
nuclei \cite{Cayron2007ARPGE,Germain2012ParentReconstruction}, by voting
\cite{Huang2020AZtecCrystal,Niessen2022ParentGrains} or by graph clustering
\cite{Nyyssonen2018Reconstruction,Gomes2021RandomWalk,Hielscher2022VariantGraph}.
Most of their assumptions sit in tolerance angles, minimum numbers of votes, merge
thresholds and the order of the operations, where they cannot be examined one at a time.
Annealing twins show the consequence: on each of
the seven measured steel maps considered here, the most frequent orientation
error of the variant graph method of MTEX is the assignment to a
$\Sigma 3$ twin of the measured parent. Previous work has reassigned pixels
between neighbouring parents \cite{Birch2025Resort}, repaired twin boundaries by a
phase field simulation \cite{Sun2023TwinPhaseField} or placed them largely by hand
along the trace of the twin plane
\cite{Cluff2018Reconstruction,Sun2021TwinBoundaries}. Explicit models have
been formulated on the pixels of the map, as an energy for titanium
\cite{Zaitzeff2021BetaTD} and as a Bayesian estimate with graph cuts for
steel \cite{Brust2021AusRecon}. For ausformed martensite, Shimizu et
al.~\cite{Shimizu2026Genetic} choose one variant per block and maximise the agreement of
neighbouring blocks over the whole map by a genetic algorithm.

We state the assumptions as an energy over the child grains. Its terms
are the assumptions, its parameters say how much each of them counts, and
its minimiser is the reconstruction. We study two such energies. The
neighbour energy asks neighbouring child grains to agree on their parent. The
region energy asks for one orientation per parent grain and for short
boundaries. We test both, together with the variant graph method, on $249$ maps with a known
reference: $49$ measured maps of steels, cobalt and a titanium alloy, and $200$ simulated ones.

\begin{figure}[htbp]
  \centering
  \includegraphics[width=\textwidth]{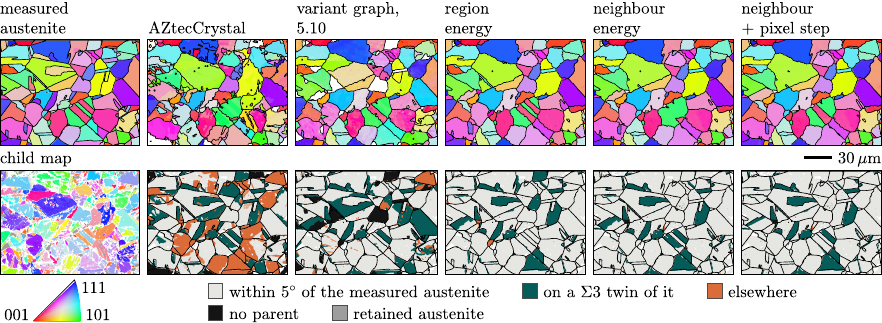}
  \caption{A first comparison on continuous cooling bainite, the last map of the experiment at $415^{\circ}$C. All
    reconstructions use its retained austenite. Top:
    the measured austenite and the reconstructed parent orientations, those of
    AZtecCrystal and of the variant graph method in MTEX 5.10 as published
    \cite{Taylor2023Data} and those of the two energies of this paper. The pixel step lets a twin boundary pass
    through child grains. Black lines separate parents more than $5^{\circ}$ apart, white is without a parent. Bottom: the child map,
    with the retained austenite grey and pixels that are not indexed white,
    and the bainite pixels by the angle of their parent to the measured
    austenite, with the measured boundaries in black. Orientations are coloured by the crystal
    direction along the map normal. For the display narrow gaps between the
    bainite pixels are closed, and in the parent orientations regions and
    holes below $30$ pixels take the parent around them. The boundaries are smoothed by less than a pixel.}
  \label{fig:methodsCcb}
\end{figure}

\Cref{fig:methodsCcb} gives a first comparison, on a bainite map whose austenite was
measured on the same area \cite{Taylor2024InSitu,Taylor2023Data}. The reconstructions published with this map, with
AZtecCrystal and with the variant graph method in MTEX 5.10, find the measured
parent orientation within $5^{\circ}$ on $53$ and $67\,\%$ of the child pixels. Our two
energies find it on $85$ to $88\,\%$. \Cref{sec:published} compares them on all three maps that were
published with these reconstructions and shows how much of the lead is due to the energies.

The contributions of this paper are the following.

\begin{enumerate}[label=(\roman*)]
\item \emph{The neighbour energy (N).} It assumes only that neighbouring child
  grains of one parent agree (\cref{sec:energy}). Every child grain takes one of its own
  candidate parent orientations, so the parent orientation may turn slowly
  within a parent grain and jump at its boundary. The energy has a single
  parameter, an angular tolerance. The objective of Shimizu et al.~\cite{Shimizu2026Genetic}
  has the same form. We minimise the energy by mean field annealing
  \cite{PetersonSoderberg1989MeanField} and extend it by a rule for annealing twins. Voting and the clustering of the
  variant graph can be read as simpler ways to lower the same energy
  (\cref{sec:relations}).
\item \emph{The region energy (R).} It assumes one orientation per parent grain
  and short boundaries (\cref{sec:energy}). It balances the misfit of the child grains to the
  orientation of their region against the length of the region boundaries,
  and the misfit it tolerates is estimated from the map. Distant child
  grains of a parent thus support a common orientation.
\item \emph{Host and twins.} The region energy can answer the first question alone, with a parent and its
  twins treated as equivalent (\cref{sec:members}). To tell host and twins apart, both
  energies also use the trace of the twin plane, along which
  a coherent twin boundary runs (\cref{sec:geometry}).
\item \emph{Twin boundaries through child grains.} A child grain that fits
  host and twin alike can straddle their boundary. An optional last step
  chooses between host and twin pixel by pixel and favours boundaries along
  the trace (\cref{sec:pixel}). N+ and R+ denote the results after this step.
\item \emph{Simulated maps with a known parent.} We grow twinned parent
  grains, let blocks of laths grow inside them and measure the result as an
  EBSD map with noise, pixels that are not indexed and an error of registration
  (\cref{sec:simulation}). We draw $200$ maps with
  different microstructures from a range that contains the measured ones.
\item \emph{One score for three kinds of reference.} Measured pairs of a
  hot austenite map and a child map of the same area are the direct test, but
  only few are available. We use $25$ child maps of seven areas
  \cite{Taylor2024InSitu,Taylor2023Data,Collins2024SA540,Collins2024Data,TaylorWAAMData,Taylor2024WAAM,Taylor2024WAAMData}.
  Simulated maps exist in any number, here $200$, but they are only as true as their
  model of the transformation. A retained parent phase is common, and has
  served to validate reconstructions before
  \cite{Brust2021AusRecon,Birch2025Resort}, but it gives a reference only
  beside it. We hide it on $24$ public maps of six steels, cobalt and a titanium alloy.
  We use all three references with the same score (\cref{sec:learning}) to compare the two energies with
  the variant graph method \cite{MTEX,Hielscher2022VariantGraph}.
\end{enumerate}

We kept both energies deliberately simple. The neighbour energy has
one term and the region energy two, and one set of default parameters serves all maps
(\ref{app:parameters}).

\section{Theory}
\label{sec:theory}

This section leads from the child grains to the parent grains (\cref{tab:workflow}).
Every child grain has a finite set of candidate parent orientations (\cref{sec:notations}). Two energies
state which choice among them we prefer (\cref{sec:energy}), and their minimisation gives every child grain
a parent orientation (\cref{sec:computing}). Where the parent phase forms twins, both energies are extended
to use the twin law (\cref{sec:geometry,sec:members}), and an optional last step decides between a parent
and its twin pixel by pixel (\cref{sec:pixel}). \Cref{sec:retained} adds the parent grains that a partly
transformed map still contains.

\begin{table}[htbp]
  \centering
  \small
  \caption{The two methods at a glance.}
  \label{tab:workflow}
  \begin{tabular}{@{}>{\raggedright\arraybackslash}p{.2\linewidth}>{\raggedright\arraybackslash}p{.36\linewidth}>{\raggedright\arraybackslash}p{.36\linewidth}@{}}
    \toprule
    & neighbour energy (N) & region energy (R) \\
    \midrule
    assumption & neighbouring child grains agree on their parent & one orientation per parent grain, short boundaries \\
    each child grain gets & one of its own candidate orientations, averaged with those of agreeing neighbours & the orientation of its region \\
    twins, optional & a twin boundary along the trace of the twin plane keeps $3/4$ of its cost & parent and twins are first found together, then a twin boundary along the trace keeps $1/32$ of its cost \\
    pixel step, optional & parent or twin, pixel by pixel (N+) & parent or twin, pixel by pixel (R+) \\
    parent grains & the orientation may turn within a grain & one orientation per grain \\
    \bottomrule
  \end{tabular}
\end{table}

\subsection{The child grain map and candidate parent orientations}
\label{sec:notations}

The starting point of our analysis is an EBSD map of a partly or fully
transformed material, segmented into child grains (\ref{app:grains}). We denote
the mean orientation of the child grain $i$ by $g_{i}$, its area by $a_{i}$, and
the length of the common boundary of two neighbouring child grains $i\sim j$ by
$\ell_{ij}$. We first treat the child grains alone.

During the transformation, one parent grain can give rise to several
distinct child orientations. These are the child
\emph{variants} of that parent. Conversely, a single measured child
orientation $g_{i}$ is compatible with several parent orientations
\begin{equation}
  \label{eq:candidates}
  g_{i}^{v} = g_{i}\, S_{v}\, \gpc, \qquad S_v \in \mathcal S_{\mathrm c},
\end{equation}
where $g_i$ maps child crystal coordinates to specimen coordinates,
$S_v$ is a rotational symmetry of the child crystal and the orientation
relationship $\gpc$ maps parent to child crystal coordinates. We take $\gpc$ as
known. \ref{app:or} describes how to obtain it.
We call the distinct $g_i^v$ up to parent symmetry the \emph{candidates}
of $i$.

Under the Kurdjumov--Sachs relationship a martensite grain has 24 distinct
candidate austenite orientations once equivalent parent orientations are
identified. The corresponding count is 12 for Nishiyama--Wassermann and
six for a hexagonal $\alpha$ grain formed from $\beta$ titanium under the
Burgers relationship. Two neighbouring grains of different variants may
therefore be far apart in the child orientation map yet have nearly the
same candidate parent. Agreement among several variants gives stronger
evidence for that parent orientation.

For a child grain formed in a single parent domain, one candidate
represents that parent up to transformation scatter. Several may be
plausible. Between the Kurdjumov--Sachs and Nishiyama--Wassermann
relationships the candidates come in pairs. Their separation decreases
from $10.5^{\circ}$ to zero as the latter relationship is approached.

\subsection{Two energies for the parent microstructure}
\label{sec:energy}
\label{sec:misfit}
\label{sec:consensus}
\label{sec:consensusModel}

Parent grain reconstruction means assigning a parent orientation to each child
grain $i = 1, \dots, n_{\mathrm c}$. This problem is ill posed, as every choice
of one candidate per child grain fits the measured orientations equally well.
To choose among these solutions we need additional assumptions, which model our
prior knowledge about the parent microstructure. We state them as an energy and
take the parent microstructure that minimises it. In this subsection we
introduce two simple energies for this purpose. The first compares each child grain with its neighbours
only, the second with all child grains of its parent grain. Both favour large parent grains
with short boundaries. The algorithms of \cref{sec:computing} seek a low value
of each energy without a guarantee of a global minimum.

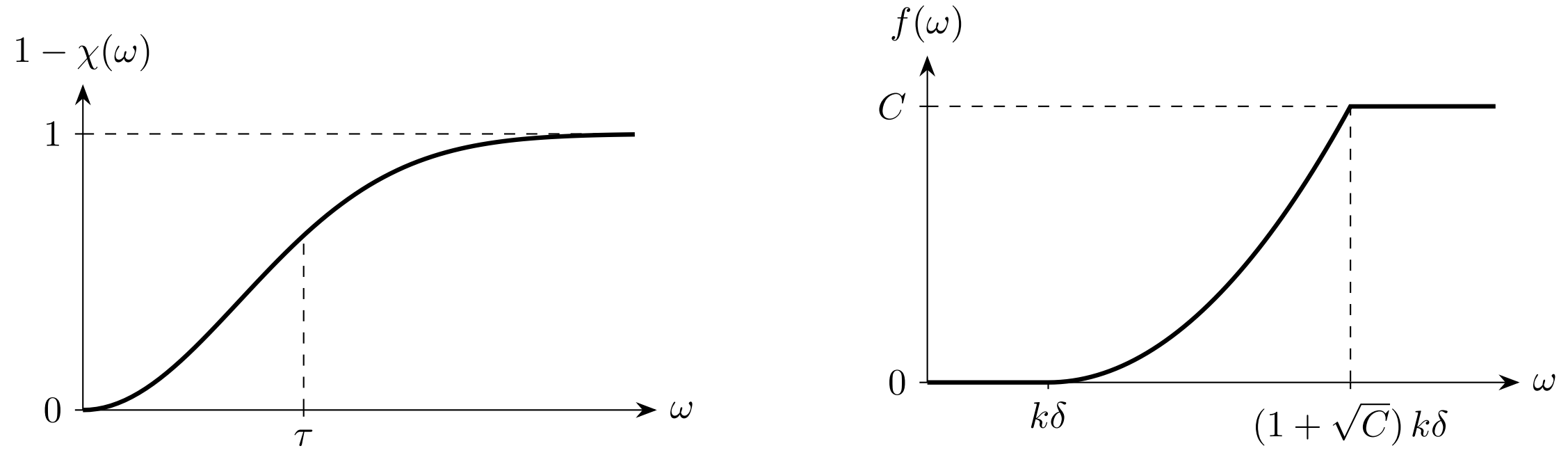
\begin{figure}[htbp]
  \centering
  \begin{tikzpicture}[x=0.42cm, y=2.625cm, >={Stealth[length=2mm]}]
    \draw[->] (0,0) -- (13,0) node[right] {$\omega$};
    \draw[->] (0,0) -- (0,1.18) node[above] {$1 - \chi(\omega)$};
    \draw[dashed, thin] (0,1) -- (12.5,1);
    \draw[very thick] plot[domain=0:12.5, samples=80] (\x, {1-exp(-\x*\x/25)});
    \draw (0,1) -- (-0.18,1) node[left] {$1$};
    \draw (0,0) -- (-0.18,0) node[left] {$0$};
    \draw[dashed, thin] (5,0) -- (5,0.632);
    \draw (5,0) -- (5,-0.024) node[below, align=center]
      {$\tau$};
  \end{tikzpicture}
  \hfill
  \begin{tikzpicture}[x=1.15cm, y=0.42cm, >={Stealth[length=2mm]}]
    \draw[->] (0,0) -- (4.9,0) node[right] {$\omega$};
    \draw[->] (0,0) -- (0,7.4) node[above] {$f(\omega)$};
    \draw[dashed, thin] (0,6.25) -- (3.5,6.25) -- (3.5,0);
    \draw[very thick] (0,0) -- (1,0)
      -- plot[domain=1:3.5, samples=50] (\x, {(\x-1)^2}) -- (4.7,6.25);
    \draw (0,6.25) -- (-0.065,6.25) node[left] {$C$};
    \draw (0,0) -- (-0.065,0) node[left] {$0$};
    \draw (1,0) -- (1,-0.15) node[below, align=center]
      {$k \delta$};
    \draw (3.5,0) -- (3.5,-0.15) node[below, align=center]
      {$(1 + \sqrt{C})\, k \delta$};
  \end{tikzpicture}
  \caption{Cost of a misorientation in the neighbour energy per unit
    boundary length (left) and of a misfit in the region energy per unit
    child area (right). At $5^{\circ}$ the costs are $0.63$ and $2.25$
    for the defaults in \cref{tab:defaults} and $k=1$.}
  \label{fig:loss}
\end{figure}

\paragraph{The neighbour energy}
A possible reconstruction is described by a vector
$\vec v = (v_{1}, \dots, v_{n_{\mathrm c}})$ that specifies for each child grain
$i$ its parent orientation $g_{i}^{v_{i}}$. The common boundary of two
neighbouring child grains $i \sim j$ becomes a parent grain boundary whenever
the misorientation angle $\omega(g_{i}^{v_{i}}, g_{j}^{v_{j}})$ of their parent
orientations, up to the parent symmetry, exceeds a threshold $\tau$. Softening
this threshold by a Gaussian function $\chi$ (\cref{fig:loss}, left) we obtain
the \emph{neighbour energy}
\begin{equation}
  \label{eq:consensus}
  E_{\mathrm N}(\vec v) = \sum_{i \sim j} \ell_{ij}\,
  \Bigl(1 - \chi\bigl(\omega(g_{i}^{v_{i}}, g_{j}^{v_{j}})\bigr)\Bigr),
  \qquad
  \chi(\omega) = \exp\Bigl(-\frac{\omega^{2}}{\tau^{2}}\Bigr).
\end{equation}
It approximates the total length of the parent grain boundaries of the
reconstruction $\vec v$. We call $\chi$ the \emph{agreement} of two parent
orientations and $\tau$ its tolerance. At the angle $\tau$ a boundary costs
$1 - \exp(-1) \approx 0.63$ of its length. Minimising the neighbour energy over all
vectors $\vec v$ gives the reconstruction with the shortest parent grain
boundaries in this sense.

\paragraph{The region energy} Another way of describing a possible
reconstruction is by a vector $\vec p = (p_{1}, \dots, p_{n_{\mathrm c}})$ that
specifies for each child grain $i$ the parent grain $p_{i}$ it belongs to. The
child grains with $p_{i} = p$ form the \emph{region} $R_{p}$ of the parent grain
$p$, which has a single parent orientation $g_{p}$. The \emph{region energy}
\begin{equation}
  \label{eq:energy}
  E_{\mathrm R}(\vec p) = \sum_{p = 1}^{n_{\mathrm p}} \sum_{i \in R_{p}} a_{i}\,
  f\bigl(\omega(g_{i}^{v_{i}}, g_{p})\bigr) \; + \; \lambda\, L(\vec p),
  \qquad
  L(\vec p) = \sum_{\substack{i \sim j \\ p_{i} \neq p_{j}}} \ell_{ij},
\end{equation}
measures simultaneously how well the child grains fit the parent orientation of
their region and how long the boundaries between the regions are. Here
$g_{i}^{v_{i}}$ is the candidate of the child grain $i$ nearest to $g_{p}$, so
$v_{i}$ is not chosen as in $E_{\mathrm N}$ but follows from the region. The
angle between the two is the \emph{misfit} of the child grain, and the penalty
$f$ grows with it (\cref{fig:loss}, right). The parameter $\lambda$ is the cost
of a boundary per unit length. The orientations $g_{p}$ are no further unknowns:
for given regions they are those that make the first term smallest.

The two terms pull in opposite directions. If every child grain were a region of
its own, we could choose one of its candidates as $g_{p}$ and the first term would vanish,
but $L(\vec p)$ would be largest, as every child grain boundary would be a parent
grain boundary. If, on the other hand, all child grains formed one region, the
second term would vanish, but all child grains would have to fit one common
parent orientation.

A new region therefore has to improve the fit by more than its boundary costs,
and the larger $\lambda$ is, the larger is the smallest parent grain that
survives (\ref{app:parameters}).

\paragraph{Comparison} In
$E_{\mathrm N}$ a child grain is compared with its neighbours only. The parent orientation may turn
slowly across a parent grain, and two distant child grains of one parent
may differ by any angle. In $E_{\mathrm R}$ it is compared with the
orientation of its region, and so with every other child grain of the
region, however distant. No region appears in $E_{\mathrm N}$. The parent grains are
read off its result, and it needs no $\lambda$, since it has
a single term. \Cref{sec:remains} discusses the consequences.

\paragraph{The penalty and the tolerances} Child grains of one parent scatter about
the ideal orientation relationship. Both energies have to tolerate this
scatter, or they would split a parent grain into pieces.

In the neighbour energy the tolerance $\tau$ has to cover the angle between the
parent orientations of neighbouring child grains of one parent. Where the two
candidates of a pair are to be told apart, it has to stay below their angle.

In the region energy a misfit up to $k \delta$ is free. Beyond it the
penalty grows quadratically up to a cap $C$, from which on a larger misfit costs no more,
\begin{equation}
  \label{eq:loss}
  f(\omega) = f_{k}(\omega) = \min\Bigl( \max\Bigl(\frac{\omega}{k \delta} - 1,\, 0\Bigr)^{2},\; C \Bigr).
\end{equation}
The angle $\delta$ is fixed and the scale $k \ge 1$ widens it to the scatter of
the map. With $s$ the area-weighted median of the misfits, taken over
regions with several variants (\ref{app:solver}), and a fixed reference angle $s_{0}$ we set
\begin{equation}
  \label{eq:scale}
  k = \max\Bigl(1,\, \frac{s}{s_{0}}\Bigr).
\end{equation}
Starting at $k = 1$, we alternate reconstruction and scale estimation.
Without the bound at $1$ the free zone could shrink below the errors of the
orientations and of the relationship, and parent grains could fall apart.
\Cref{tab:defaults} gives the default values of all parameters of this section.

\subsection{Minimisation and the parent orientations}
\label{sec:computing}

\paragraph{The neighbour energy} We minimise $E_{\mathrm N}$ by
mean field annealing \cite{PetersonSoderberg1989MeanField}
(\ref{app:solver}). Every candidate $v$ of a child grain $i$ carries a
weight $z_{i}^{v} \ge 0$ with $\sum_{v} z_{i}^{v} = 1$, equal for all its
candidates at the start. The \emph{support} of a candidate is its mean agreement
with the candidates of the neighbours, weighted by the length of the common boundary and by their weights,
\begin{equation}
  \label{eq:support}
  \psi_{i}^{v} = \frac{1}{\ell_{i}} \sum_{j \sim i} \ell_{ij} \sum_{w}
  \chi\bigl(\omega(g_{i}^{v}, g_{j}^{w})\bigr)\, z_{j}^{w},
  \qquad
  \ell_{i} = \sum_{j \sim i} \ell_{ij},
\end{equation}
and zero for a child grain without neighbours.
In every step each child grain shifts its weights towards its
candidates of largest support, more sharply from step to step, and at the
end it takes its candidate of largest weight.
Markov clustering of the variant graph also propagates support and
normalises it per child grain \cite{Hielscher2022VariantGraph} (\cref{sec:relations}).

\paragraph{The parent field}
\label{sec:consensusField}
The chosen candidate $g_{i}^{v_{i}}$ carries the scatter of its child
grain. A method with one orientation per parent grain pools that scatter
in this orientation. Here we pool it along the boundaries that agree.
The \emph{parent field} $\tilde g_{i}$ starts at the chosen candidates
and is updated a fixed number of times by
\begin{equation}
  \label{eq:field}
  \tilde g_{i} \leftarrow \mu\, \ell_{i}\, g_{i}^{v_{i}}
  + \sum_{j \sim i} \ell_{ij}\,
  \chi\bigl(\omega(g_{i}^{v_{i}}, g_{j}^{v_{j}})\bigr)\, \tilde g_{j}.
\end{equation}
This is a mean of unit quaternions. Each neighbour enters in the symmetrically equivalent
orientation nearest $g_{i}^{v_{i}}$, and the sum is normalised to unit
length. The small weight $\mu$ ties the field to the chosen candidate. A
neighbour counts the less the further its parent orientation is away, so the
field follows a parent that turns and hardly crosses a boundary far above
$\tau$. A child grain is given
its field or, to stay in the exact orientation relationship with its
parent, its chosen candidate.

\paragraph{Parent grains}
\label{sec:consensusGrains}
No step merges child grains. The parent orientations are written to the
pixels of their child grains, and the parent grains are the grains of
that map at a small threshold angle. The orientation of a parent grain
may thus turn by more than the threshold across the grain, but not from
one pixel to the next. The
support $\psi_{i}^{v_{i}}$ of the chosen candidate by the chosen candidates of
the neighbours \eqref{eq:support} is
returned per child grain. It is the mean agreement of the child grain with its neighbours along its boundary. It is no probability of being
right, as a group of ambiguous child grains can agree on a wrong parent.
A child grain without any agreeing boundary
stays a child grain.

\paragraph{The region energy} The regions and their orientations are improved in
turn: regions are proposed from the candidates of single child grains,
child grains are exchanged between regions by minimal cuts, and the
orientations are fitted again (\ref{app:solver}). Every child grain of a
region is given its orientation $g_{p}$.

\subsection{Twinned parent grains}
\label{sec:geometry}
\label{sec:families}

Parent grains can contain twins that formed before the transformation.
What a child map can tell about them does not depend on the
reconstruction method.

\paragraph{Host, twins and families} A twin of a parent grain of orientation $g$ has the
orientation $g T$ with a rotation $T$ that is fixed by the twin law of the
parent phase. By the symmetry of the parent crystal the law comes in
several equivalent versions $T_{1}, \dots, T_{n_{\mathrm t}}$, and a host of orientation
$g$ has the possible twin orientations $g T_{m}$, $m = 1, \dots, n_{\mathrm t}$.
With $T_{0} = \Id$ for the host itself we call the orientations $g T_{m}$,
$m = 0, \dots, n_{\mathrm t}$, a \emph{family} and each of them a
\emph{member}. The twin of a twin is in general not a member. A coherent twin boundary lies on a
crystal plane common to host and twin, the twin plane. We consider twin laws
for which the normal $\vec n_{m}$ of this plane
is the rotation axis of $T_{m}$. Our example is the annealing twin of
austenite, the $\Sigma 3$ twin. It is a rotation by $60^{\circ}$ about the normal
of a $\{111\}$ plane, so there are $n_{\mathrm t} = 4$ twins, one for each of the four planes.

\begin{figure}[htbp]
  \centering
  \includegraphics[width=\textwidth]{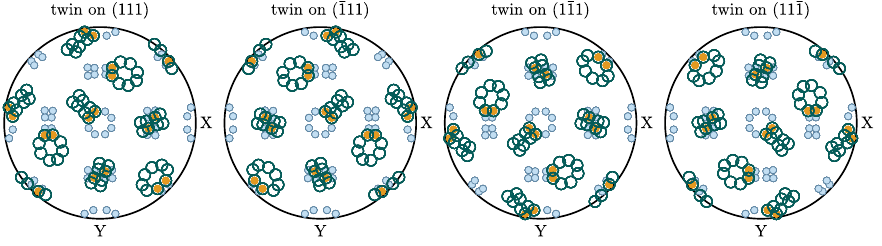}
  \caption{Shared variants under the exact Kurdjumov--Sachs relationship.
    Each $\{100\}$ pole figure of the child compares the $24$ variants
    of the parent (filled) with those of one of its four $\Sigma 3$
    twins (open circles). Only the packet in ochre is shared.}
  \label{fig:twinPackets}
\end{figure}

\paragraph{Shared variants} Host and twin can give rise to the same child orientations.
They share exactly those variants for which the twin operation, up to a symmetry of the parent and written
in child coordinates, is a symmetry operation of the child crystal. For
the $\Sigma 3$ twin of austenite these variants form a \emph{packet}: under the
Kurdjumov--Sachs relationship \cite{KurdjumovSachs1930} a $\{111\}$ plane of
austenite is parallel to a $\{110\}$ plane of the child, and six of the $24$
variants belong to the same parent $\{111\}$ plane. The rotation by $60^{\circ}$ about the normal of this plane
and the rotation by $120^{\circ}$ about it, a symmetry of the parent, add up to a half turn. This half turn is a symmetry
of the child, so a parent and its twin on that plane share these six variants
(\cref{fig:twinPackets}). The other $18$ lie $10.5^{\circ}$ or more from the nearest
variant of the twin. Under Nishiyama--Wassermann three of the $12$ variants are
shared. In titanium, $\beta$ grains that are $\Sigma 3$ twins of each other share three of
their $12$ $\alpha$ variants under the Burgers relationship.

A group of child grains that all belong to shared variants fits the host and
the twin equally well, even if it contains all six of them.
A single child grain of any other variant can distinguish the two orientations. If the measured
orientation relationship deviates slightly from the ideal one, as in steels, the
shared variants of host and twin differ by an angle comparable to the scatter within a parent. For
them, the position of the neighbours and the
direction of the boundary provide additional evidence.

\paragraph{The trace of the twin plane}
\label{sec:direction}
On a polished section a coherent twin plane intersects the surface along
a straight line, the \emph{trace}. Once the orientation $g$ of the host is known, its
direction can be predicted for every twin: it is $\vec e_3\times g\, \vec n_m$, where
$\vec e_3$ is the section normal. The trace of a plane nearly parallel to
the section is poorly determined. The two bands in \cref{fig:ambiguity} follow the same trace direction.
The trace alone cannot establish a twin:
in steels the boundaries between laths of the shared packet can run in the same direction.

\subsection{Optional extensions for twinned parent grains}
\label{sec:members}
\label{sec:twosteps}

Without further information both methods treat a twin like any other
parent grain. If the twin law of the parent phase is given, each of them can be extended
to use it. The extensions hold for any twin law of the form above.

\paragraph{The region energy modulo twinning}
A narrow twin lamella has two long sides enclosing little area. Treating
it as a separate parent introduces a boundary along each side, while
only the child grains of variants that are not shared give a clear improvement in
fit. Thus the energy in \eqref{eq:energy} can favour assigning the
entire lamella to the host, even when both sides lie along the expected
twin trace.

A child grain that fits host and twin can nevertheless help locate the
outer boundary of the family. In a first step we therefore minimise the region
energy modulo twinning. The twins $g_{p} T_{m}$ of a parent orientation
$g_{p}$ are treated as if they were symmetrically equivalent to it: the angle
$\omega$ is replaced by the smallest angle to a member of the family,
\begin{equation}
  \label{eq:angleMod}
  \omega_{\mathrm{mod}}(g, g_{p}) = \min_{m = 0,\dots,n_{\mathrm t}} \omega(g, g_{p} T_{m}).
\end{equation}
The region energy \eqref{eq:energy} becomes
\begin{equation}
  \label{eq:energyMod}
  E_{\mathrm R}^{\mathrm{mod}}(\vec p) = \sum_{p = 1}^{n_{\mathrm p}} \sum_{i \in R_{p}} a_{i}\,
  f\bigl(\omega_{\mathrm{mod}}(g_{i}^{v_{i}}, g_{p})\bigr) \; + \; \lambda\, L(\vec p),
\end{equation}
and only the angle has changed. The regions $R_{p}$ are now families, $g_{p}$ is the host of
the family, and $g_{i}^{v_{i}}$ is the candidate with the smallest angle $\omega_{\mathrm{mod}}$ to it.
A boundary between a host and its twin lies inside a region and costs nothing.
The scale $k$ is estimated from the angles $\omega_{\mathrm{mod}}$ as in \eqref{eq:scale}.

\paragraph{Separating host and twins}
The first step leaves open which child grains of a family belong to the host
and which to a twin. In a second step we therefore look for one member per child grain, the
vector $\vec m = (m_{1}, \dots, m_{n_{\mathrm c}})$, which gives the child
grain $i$ the parent orientation $g_{p_{i}} T_{m_{i}}$. We minimise the region
energy once more, now with the misfit to this orientation and a weighted length of the boundaries between the members,
\begin{equation}
  \label{eq:energyTwin}
  E_{\mathrm R}^{\mathrm{tw}}(\vec m) = \sum_{p = 1}^{n_{\mathrm p}} \sum_{i \in R_{p}} a_{i}\,
  f\bigl(\omega(g_{i}^{v_{i}}, g_{p} T_{m_{i}})\bigr) + \lambda\, L_{\mathrm{tw}}(\vec m),
  \quad
  L_{\mathrm{tw}}(\vec m) = \sum_{\substack{i \sim j,\; p_{i} = p_{j} \\ m_{i} \neq m_{j}}}
  \gamma_{ij}(m_{i}, m_{j})\, \ell_{ij}.
\end{equation}
Now $g_{i}^{v_{i}}$ is the candidate nearest to $g_{p} T_{m_{i}}$, so it changes with the member.
The families $R_{p}$, their hosts $g_{p}$ and the scale $k$ are those of the first
step, and the boundaries between families stay as they are. With all weights
$\gamma_{ij} = 1$ the second term would be the boundary length of the region
energy. A boundary between the host, $m = 0$, and the twin $m$ counts less
where it follows the trace of the twin plane,
\begin{equation}
  \label{eq:weight}
  \gamma_{ij}(0, m) = \gamma_{ij}(m, 0) =
  \begin{cases}
    \gamma_{\mathrm R} & \text{if the boundary runs along the trace
      of the twin plane $m$,} \\
    1 & \text{otherwise.}
  \end{cases}
\end{equation}
The boundary runs along the trace if its measured direction $\vec t_{ij}$
is within $\alpha_{\mathrm t}$ of it. If the plane is inclined by less than
$\theta_0$ to the section, the weight is $1$, as it is for a boundary
between two different twins.

Connected child grains of one
family assigned to the same member form a reconstructed parent \emph{domain}, and
every domain has one orientation. In reporting the
reconstruction we call the member with the largest area the host. This changes
no orientation, but another member can then be the twin of a twin of the reported host.

\paragraph{The twin rule of the neighbour energy}
\label{sec:consensusTwins}
\label{sec:twinRule}
The neighbour energy needs no families. In \eqref{eq:consensus} a host and its twin are just two
different parent orientations, and the boundary between them costs its full length. The extension makes this
boundary cheaper where it can be a coherent twin boundary. The energy becomes
\begin{equation}
  \label{eq:consensusTwin}
  E_{\mathrm N}^{\mathrm{tw}}(\vec v) = \sum_{i \sim j} \ell_{ij}\, c_{ij}(v_{i}, v_{j}),
\end{equation}
where $c_{ij}(v, w)$ is the cost per unit length of the boundary between the child grains $i$ and $j$ if they take their candidates
$v$ and $w$. Up to the scatter of the orientations it has three values, with the trace that of the common twin plane,
\begin{equation}
  \label{eq:costCases}
  c_{ij}(v, w) \approx
  \begin{cases}
    0 & \text{if $g_{i}^{v}$ and $g_{j}^{w}$ are the same parent orientation,} \\
    \gamma_{\mathrm N} & \text{if they are twins and the boundary runs along the trace,} \\
    1 & \text{otherwise.}
  \end{cases}
\end{equation}
The weight $\gamma_{\mathrm N} < 1$ is the share of its cost that a twin boundary along its trace keeps, by default $3/4$. To
allow for the scatter we compare the orientations by the function $\chi$ of \eqref{eq:consensus},
\begin{equation}
  \label{eq:costTwin}
  c_{ij}(v, w) = 1 - \chi\bigl(\omega(g_{i}^{v}, g_{j}^{w})\bigr)
  - (1 - \gamma_{\mathrm N}) \sum_{m \in M} \chi\bigl(\omega(g_{i}^{v} T_{m}, g_{j}^{w})\bigr).
\end{equation}
The first two terms are those of \eqref{eq:consensus}. The sum lowers the cost to $\gamma_{\mathrm N}$ at a twin boundary: its term $m$ is close to $1$ if
$g_{j}^{w}$ is the twin $m$ of $g_{i}^{v}$, and close to $0$ otherwise. The set $M$ contains the twins whose plane passes both tests of
\eqref{eq:weight}: its trace lies within $\alpha_{\mathrm t}$ of the direction $\vec t_{ij}$ of the boundary,
and it is inclined by $\theta_{0}$ or more to the section. For these tests the normal of the plane is
the mean of the two normals that $g_{i}^{v}$ and $g_{j}^{w}$ give, so that $i$ and $j$ play the same role.

The minimisation stays the same, with the agreement $1 - c_{ij}(v, w)$ in place of $\chi(\omega(g_{i}^{v}, g_{j}^{w}))$ in the support
\eqref{eq:support}. The parent field \eqref{eq:field} keeps the agreement $\chi$, so it does not average a host with its twin.

The lower cost matters for the shared variants. In steels a sheaf of
laths that grew along the plane its parent shares with a twin has its long side on that
plane, where it borders the twin. As a child grain of a shared variant it has
a candidate that agrees with the twin, and at the full cost its long side pulls it over to the twin.
The weight stays close to $1$ on purpose. The boundaries between the
laths of one packet lie on the trace of the plane of that packet as
well, so a lower one decouples host and twin inside a packet. A twin
boundary along its trace thus keeps most of its cost in the neighbour
energy, whereas in the region energy it is almost free.

\subsection{The optional pixel step}
\label{sec:pixel}

Both methods end with one parent orientation per child grain, so a twin
boundary can only follow the boundaries of the child grains. A child grain of a
shared variant, however, may extend across the twin boundary, since it fits the host and
the twin alike (\cref{sec:geometry}). No single parent orientation is right for such a child
grain. For twinned parents, an optional last step therefore chooses between the host and its twins
for every pixel.

We describe the step after the region energy. The families and their hosts are kept. Let $p_{x}$ be the
family of the child grain that contains the pixel $x$. The unknown is now one member $m_{x}$ per pixel, which gives the pixel the parent orientation
$g_{p_{x}} T_{m_{x}}$. We minimise the energy \eqref{eq:energyTwin} once more, with pixels of area $1$ in place of the child grains,
\begin{equation}
  \label{eq:energyPixel}
  E_{\mathrm R}^{\mathrm{px}}(\vec m) = \sum_{x} \Bigl(
  f\bigl(\bar\omega_{x}(g_{p_{x}} T_{m_{x}})\bigr) + \eta_{x}(m_{x}) \Bigr)
  \; + \; \lambda\, L_{\mathrm{px}}(\vec m).
\end{equation}
As before, the first term is the misfit of the pixels to their parent orientations and the last one the weighted length of the
boundaries between the members.

\emph{The misfit.} The orientation of a single pixel is noisy. We therefore take for $\bar\omega_{x}(g)$ the angle between
$g$ and the nearest candidate of a pixel, averaged over the pixels of the same child grain within a small radius of $x$.
The price $\eta_{x}(m)$ is $0$ if the child grain of $x$ or a neighbouring child grain of the family has the member $m$, and $\eta$ otherwise. A twin
that no child grain nearby belongs to thus needs a better fit.

\emph{The boundary length.} A twin boundary should be cheap along the trace of the twin plane and expensive in any other direction. Where the boundary
between the host and the twin $m$ runs at an angle $\varphi$ to the trace of the twin plane $m$, its length counts with the weight
\begin{equation}
  \label{eq:weightPixel}
  \sqrt{\varepsilon_{\mathrm t}^{2} \cos^{2}\varphi + \sin^{2}\varphi},
  \qquad \varepsilon_{\mathrm t} < 1,
\end{equation}
which grows from $\varepsilon_{\mathrm t}$ along the trace to $1$ across it. As in \eqref{eq:weight}, the weight is $1$ if the plane
is inclined by less than $\theta_{0}$ to the section, and between two different twins.

On a grid of pixels every boundary is a staircase, and a single stair shows neither its length nor its direction. We therefore count pairs of pixels
that the boundary separates. Let $x \sim y$ denote two pixels of one family that are at most a few steps apart. Then
\begin{equation}
  \label{eq:lengthPixel}
  L_{\mathrm{px}}(\vec m) = \sum_{\substack{x \sim y \\ m_{x} \neq m_{y}}} w_{xy}(m_{x}, m_{y}).
\end{equation}
The longer a straight boundary is, the more pairs it separates, and its direction decides which ones. Two pixels one behind the other
in the direction of the trace are separated by a boundary across the trace, but not by one along it. Pairs close to this direction
therefore get a large weight $w_{xy}$, the others a small one. The weights are chosen such that the sum
over the pairs separated by a straight boundary of any direction is close to its length times \eqref{eq:weightPixel} (\ref{app:solver}).

The parent grains are the
grains of the map of the orientations $g_{p_{x}} T_{m_{x}}$ at a small threshold angle.
Pixels whose misfit to their parent orientation is too large are left out at first, and are filled where a parent
grain surrounds them.

The same step can follow the neighbour energy, which has no families. Neighbouring child grains whose
field orientations agree or are twins are first gathered into families, and the field orientation of
a child grain, turned back from its member, is its own \emph{local} host (\ref{app:solver}). The step
thus follows a parent that turns. After either energy it can move a twin boundary through a child
grain, but not a boundary between two families.

\subsection{Retained parent grains}
\label{sec:retained}

In a partly transformed map some grains are still in the parent phase. The orientation $g_{r}$ of
such a \emph{retained} grain $r$ is measured directly, without the orientation relationship. Both
energies therefore treat it as a grain with a single candidate, $g_{r}$ itself. The sums in
\eqref{eq:consensus} and \eqref{eq:energy} then run over child grains and retained grains alike, and the
extensions for twins and the pixel step carry over. The parent orientation of a retained grain is always
the measured one.

Only the penalty of the region energy differs. The free zone and the cap of $f$ allow for the scatter
of child grains about the orientation relationship, which plays no role for a retained grain. In the region $R_{p}$ it costs
\begin{equation}
  \label{eq:retainedR}
  a_{r} \Bigl(\frac{\omega(g_{r}, g_{p})}{k \delta}\Bigr)^{2}
\end{equation}
in place of $a_{r}\, f(\omega(g_{r}, g_{p}))$. Retained grains do not enter the estimate of the scale $k$.

A small grain may be indexed as the parent phase by mistake and would then mislead the
reconstruction. A retained grain is therefore treated as not indexed if it touches no other retained grain and no
neighbouring child grain confirms it. A child grain confirms it if one of its candidates
lies within an angle $\alpha_{\mathrm r}$ of $g_{r}$ or, for twinned parents, of one of the twins
$g_{r} T_{m}$.

\section{Reconstruction accuracy}
\label{sec:learning}
\label{sec:consensusResults}

In this section we compare the reconstruction accuracy of our two energies with
that of the variant graph method \cite{Hielscher2022VariantGraph}. We use $249$
EBSD maps whose parent orientations we know, at least in part. For $25$ of them,
from heating-stage experiments on bainitic and martensitic steels, the austenite
had been mapped on the same area before it transformed. Another $24$ maps, of
bainitic or martensitic steels, cobalt and a titanium alloy, retain enough of the
parent phase to check a reconstruction that does not see it. The other $200$ maps
are simulated, with laths that grow in twinned austenite grains.
\Cref{tab:summary} summarises all maps together with the scores of the
methods. \Cref{sec:setup} describes the three types of maps and the score,
\cref{sec:simulation} the simulation, and \ref{app:benchmark} gives the details
of every data set.

The table separates the first two questions of the introduction. All methods use the orientation relationship
measured with the known parent. The neighbour energy is ahead of the variant graph method in
every row, up to a twin as well as for the orientation itself. On the measured and the simulated parents the two energies are about equally good up to a twin.
What they still get wrong there is mostly the choice between host and twin, and only this choice can be improved by the pixel step.
The $95\,\%$ interval of the lead of N over V is $1.6$ to $5.6$ points over the seven pairs and $5.8$ to $7.6$ points over the simulated maps.
That of the difference between N+ and R+ contains zero on the pairs and on the frames. \Cref{sec:remains} discusses where the two energies differ.

\subsection{The benchmark}
\label{sec:setup}

\begin{table}[!htb]
  \centering
  \small
  \caption{The maps of the benchmark and two scores, both in per cent of the child pixels with a reference. A reconstructed parent
    orientation is right up to a twin if it lies within $5^{\circ}$ of the reference or of one of its twins, and right if it lies
    within $5^{\circ}$ of the reference itself. V is the variant graph method, N the neighbour energy
    and R the region energy. N+ and R+ are N and R after refinement by the
    pixel step (\cref{sec:pixel}), which hardly changes the first score. For the simulated maps the number of maps is given in brackets.
    Pixels left without a parent are scored with the nearest parent orientation.}
  \label{tab:summary}
  \begin{tabular*}{\linewidth}{@{\extracolsep{\fill}}l*{8}{c}@{}}
    \toprule
    & \multicolumn{3}{c}{Right up to a twin} & \multicolumn{5}{c}{Right orientation} \\
    \cmidrule(lr){2-4}\cmidrule(l){5-9}
    Maps & V & N & R & V & N & R & N+ & R+ \\
    \midrule
    \multicolumn{9}{@{}l}{\rlap{\emph{Measured parents}}} \\
    \multicolumn{9}{@{}l}{\rlap{\quad pairs, child phase only}} \\
    \qquad IB & $95.1$ & $98.3$ & $98.4$ & $83.5$ & $89.2$ & $88.1$ & $89.2$ & $89.6$ \\
    \qquad SA-540 & $79.9$ & $87.9$ & $87.1$ & $65.1$ & $72.5$ & $72.5$ & $74.8$ & $74.4$ \\
    \qquad AerMet & $95.2$ & $97.4$ & $97.6$ & $85.0$ & $87.7$ & $88.9$ & $89.4$ & $90.2$ \\
    \qquad CCB & $93.4$ & $97.2$ & $97.4$ & $76.1$ & $79.2$ & $80.3$ & $81.0$ & $82.5$ \\
    \qquad 300M Test1 & $96.7$ & $99.1$ & $99.1$ & $86.9$ & $89.7$ & $85.7$ & $90.8$ & $89.1$ \\
    \qquad 300M Test2 & $93.0$ & $93.8$ & $92.6$ & $80.5$ & $81.7$ & $77.9$ & $81.5$ & $79.2$ \\
    \qquad 300M field 3 & $96.3$ & $98.6$ & $98.7$ & $90.8$ & $93.3$ & $92.1$ & $93.1$ & $92.6$ \\
    \qquad mean of the seven pairs & $92.8$ & $96.0$ & $95.8$ & $81.1$ & $84.8$ & $83.6$ & $85.7$ & $85.4$ \\
    \addlinespace
    \multicolumn{9}{@{}l}{\rlap{\quad in situ frames, retained austenite visible, seven per experiment}} \\
    \qquad CCB & $96.7$ & $99.8$ & $99.8$ & $82.2$ & $87.1$ & $86.2$ & $89.8$ & $90.1$ \\
    \qquad AerMet & $97.1$ & $97.4$ & $97.7$ & $90.6$ & $91.5$ & $91.5$ & $92.6$ & $92.5$ \\
    \qquad IB & $96.6$ & $98.7$ & $98.7$ & $87.5$ & $91.3$ & $90.5$ & $91.8$ & $91.3$ \\
    \qquad mean of the $21$ frames & $96.8$ & $98.6$ & $98.8$ & $86.8$ & $90.0$ & $89.4$ & $91.4$ & $91.3$ \\
    \midrule
    \multicolumn{9}{@{}l}{\rlap{\emph{Simulations}}} \\
    \multicolumn{9}{@{}l}{\rlap{\quad $200$ maps, by area in twins and by child grains per parent}} \\
    \qquad twins below $10\,\%$ (43) & $88.9$ & $93.5$ & $92.2$ & $85.7$ & $90.3$ & $88.0$ & $90.3$ & $87.8$ \\
    \qquad twins $10$ to $30\,\%$ (72) & $87.5$ & $94.5$ & $94.1$ & $78.8$ & $86.8$ & $86.0$ & $87.5$ & $86.8$ \\
    \qquad twins above $30\,\%$ (85) & $89.3$ & $94.4$ & $95.3$ & $76.1$ & $82.6$ & $82.4$ & $83.3$ & $83.9$ \\
    \qquad below $15$ grains (59) & $78.3$ & $89.8$ & $89.6$ & $64.1$ & $77.1$ & $76.5$ & $77.8$ & $77.5$ \\
    \qquad $15$ to $50$ grains (78) & $90.9$ & $95.2$ & $95.2$ & $81.5$ & $86.8$ & $85.7$ & $87.4$ & $86.6$ \\
    \qquad $50$ grains and more (63) & $95.3$ & $97.1$ & $97.3$ & $90.2$ & $92.8$ & $91.9$ & $93.0$ & $92.5$ \\
    \qquad mean of the $200$ maps & $88.6$ & $94.2$ & $94.2$ & $79.1$ & $85.8$ & $84.9$ & $86.3$ & $85.8$ \\
    \midrule
    \multicolumn{9}{@{}l}{\rlap{\emph{Hidden retained parent}}} \\
    \quad vessel steel & $90.5$ & $94.2$ & $91.9$ & $87.3$ & $91.3$ & $88.1$ & $89.9$ & $87.1$ \\
    \quad bainite, $350\,^{\circ}\mathrm{C}$ & $98.5$ & $98.7$ & $98.6$ & $96.4$ & $97.4$ & $96.8$ & $97.2$ & $96.9$ \\
    \quad C75 steel, mean of nine maps & $98.6$ & $98.9$ & $98.6$ & $91.0$ & $92.1$ & $91.0$ & $91.1$ & $90.6$ \\
    \quad 1C steel, mean of three maps & $99.0$ & $99.1$ & $98.0$ & $92.3$ & $92.5$ & $90.7$ & $91.9$ & $90.7$ \\
    \quad 17-4~PH steel, mean of two maps & $88.4$ & $94.7$ & $88.4$ & $82.7$ & $89.1$ & $81.2$ & $88.8$ & $81.2$ \\
    \quad Q\&P steel & $96.8$ & $99.7$ & $99.2$ & $91.9$ & $95.9$ & $96.9$ & $97.3$ & $97.3$ \\
    \quad cobalt, mean of six maps & $95.4$ & $99.7$ & $100.0$ & $91.2$ & $95.6$ & $94.6$ & $95.2$ & $94.4$ \\
    \quad Ti--6Al--4V, powder bed fusion & $98.8$ & $99.5$ & $98.9$ & $98.7$ & $99.4$ & $98.6$ & -- & -- \\
    \bottomrule
  \end{tabular*}
\end{table}

\paragraph{Measured parents}
On seven pairs of maps (\cref{tab:maps}) a hot austenite scan shows the parent grains of the transformed microstructure in the
same area: isothermal bainite (IB), continuous cooling bainite (CCB) and AerMet~100 martensite
\cite{Taylor2024InSitu,Taylor2023Data}, SA-540 martensite \cite{Collins2024SA540,Collins2024Data} and three fields of additively
manufactured 300M steel \cite{TaylorWAAMData,Taylor2024WAAM,Taylor2024WAAMData}. Apart from the orientation relationship the methods see the child phase only.
The IB, CCB and AerMet experiments also give seven in situ frames each, on which the retained austenite is visible
(\ref{sec:framesData}). The last frame of each is the child map of the pair, so that pairs and frames are $25$ different child maps.

\paragraph{Simulated maps}
Each simulated map has a microstructure of
its own, drawn from the range that the measured pairs span and somewhat beyond.
\Cref{sec:simulation} describes how they are made.

\paragraph{Hidden retained parent}
A retained parent phase can guide a reconstruction
\cite{Cayron2007ARPGE,Niessen2022ParentGrains} or serve as a reference
\cite{Brust2021AusRecon,Birch2025Resort}. We hide it from all three
methods and test each child grain against its bordering retained
grains. Those within $5^{\circ}$ of a candidate \eqref{eq:candidates}
qualify. We count the closest
to the reconstruction. Retained grains that fit no child grain beside
them, such as misindexed ones, are thus no reference. This test needs only
one scan, but covers only neighbours of retained grains. It underrates the pixel step, since a child grain between a parent and
its twin counts as right with either.

We apply it to $24$ public maps of six steels, of cobalt and of a titanium alloy
(\cref{tab:publicMaps}) and to the $21$ in situ frames, whose retained austenite we now hide.
\ref{sec:hiddenData} gives the settings and the maps we left out.

\paragraph{Score and reconstructions}
\label{sec:scores}
The score is the percentage of referenced child pixels whose parent
orientation lies within $5^{\circ}$ of the reference. Pixels of a child grain that are not indexed as the child phase count as well. Without them the mean
scores of the pairs rise by $0.5$ to $0.7$ points and keep their order. \Cref{tab:summary} also gives the share within $5^{\circ}$ of the
reference or of one of its twins. It answers the first question of the introduction, and we then say that the family is right. Both scores
test single pixels, so a parent grain that is split can still reach $100\,\%$. An unassigned
pixel takes the orientation of the nearest assigned pixel. The variant graph method leaves $5\,\%$ of the pixels of the pairs and $11\,\%$ of those of the
simulated maps unassigned, the energies at most $0.3\,\%$. At ties
we average credit across equally near pixels. We average
scores over maps with equal weight.

All three methods use the same child grains and the same orientation
relationship. We measure it on every material between the child grains and the
known parent (\ref{app:or}), so that the scores compare the reconstructions and not
the estimates of the relationship. The simulations use the relationship they were
generated with, unless we say that it is estimated. V is the variant graph method of MTEX \cite{Hielscher2022VariantGraph} (\ref{app:or}), N the
neighbour field with the twin rule and R the region orientations
after separating host and twins. N+ and R+ denote the corresponding
pixel fields after refinement. All parameters have the same default values on every map (\cref{tab:defaults}).

\subsection{Simulated maps with a known parent}
\label{sec:simulation}

\begin{figure}[!htb]
  \centering
  \includegraphics[width=\linewidth]{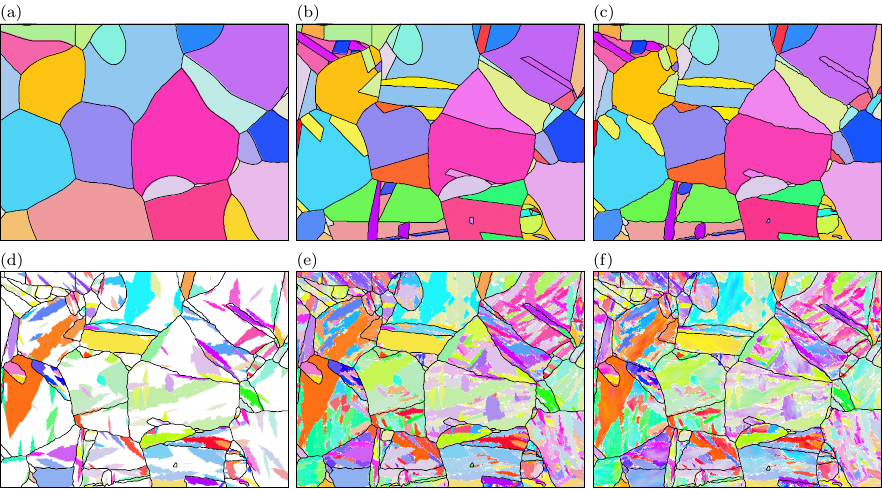}
  \caption{The steps of the simulation, for a microstructure like that of IB.
    \emph{(a)}~Section through grains that grew from nuclei in space.
    \emph{(b)}~The same grains with twins, which start as growth accidents.
    \emph{(c)}~The parents after the anneal. \emph{(d)}~Blocks of laths have
    transformed $43\,\%$ of the area. \emph{(e)}~The transformation is complete up to thin films.
    \emph{(f)}~The child map as measured. Colours give the crystal direction along the map
    normal with the key of \cref{fig:methodsCcb}, white pixels are not transformed or not indexed. Black
    lines are the boundaries of the parents, in (f) those of the reference
    map, against which the registration error displaces the children. They are smoothed by less than a pixel. The section has $440\times330$ pixels.}
  \label{fig:simulationSteps}
\end{figure}

Seven measured pairs are few, and they differ in many properties at once. If one
method is ahead on one of them, the pair does not tell which property is
the cause. We therefore simulate pairs of a parent and a child map. A simulated
map is a fair test only if it contains the difficulties of a measured one. These
are mainly parents that share variants with their twins, blocks that
continue across a boundary and orientations that scatter with a correlation in
space. Drawing such features one by one leaves open how they occur together. We let the
microstructure grow instead, first the parents, then the children
(\cref{fig:simulationSteps}). \ref{app:simulation} gives the details.

\paragraph{Parents}
Parent grains grow in space from random nuclei until they meet, and the map is a
plane section through them. An annealing twin starts as a growth accident
\cite{Gleiter1969AnnealingTwins,Mahajan1997AnnealingTwins}. On a patch of a $\{111\}$ plane of the growing crystal the
stacking flips, and what grows on beyond the patch is the twin. A second accident on a
parallel plane closes it to a lamella. Otherwise the twin extends to the boundary of the grain or
ends where the patch ends. Twins have accidents of their own. Lamellae
through a whole grain, lamellae that end inside, twins at a grain corner and
twins of twins thus result from one mechanism, and all coherent boundaries
follow the trace of their $\{111\}$ plane. A short anneal by a Potts model
\cite{Anderson1984GrainGrowth} with a low energy of the coherent twin boundaries rounds the
junctions and shortens the incoherent ends.

\paragraph{Children}
Laths of martensite form blocks and packets \cite{Morito2003LathMartensite}. A block of the simulation is a group
of laths of one variant. Blocks nucleate one after the other at parent boundaries, beside blocks that are already there and, less often, in the interior.
A block grows along the trace of its habit plane, close to a
$\{111\}$ plane of the parent, until it meets another block or the boundary of its parent. Later
blocks fill the gaps, and thin films between them stay untransformed. The variant is drawn at random with
weights that depend on the surroundings. They favour the packet of the neighbouring block, a few
dominant variants in each parent, at a twin boundary the variants of the plane that both twins share, and at every
parent boundary the variants that are nearly aligned with the child on the other side.
The last two cause the ambiguities of \cref{sec:geometry}.

\paragraph{Orientations and measurement}
A block has the orientation of its variant up to deviations of its packet, its variant and its own.
Part of its own deviation comes from the block at which it nucleated. Smooth
random fields inside the blocks and over the parents, a turn of every parent family about an axis of its own and
the noise of the pixels are added. Pixels at films and block
boundaries are not indexed. Finally the child map is displaced against the parent
map by a smooth random field, since a hot scan and the scan after the transformation are never registered
perfectly. The simulation therefore knows two references, the parent in which a child pixel
grew and the one that the displaced reference map shows there. A measured pair offers
only the second.

\begin{figure}[!htb]
  \centering
  \includegraphics[width=\linewidth]{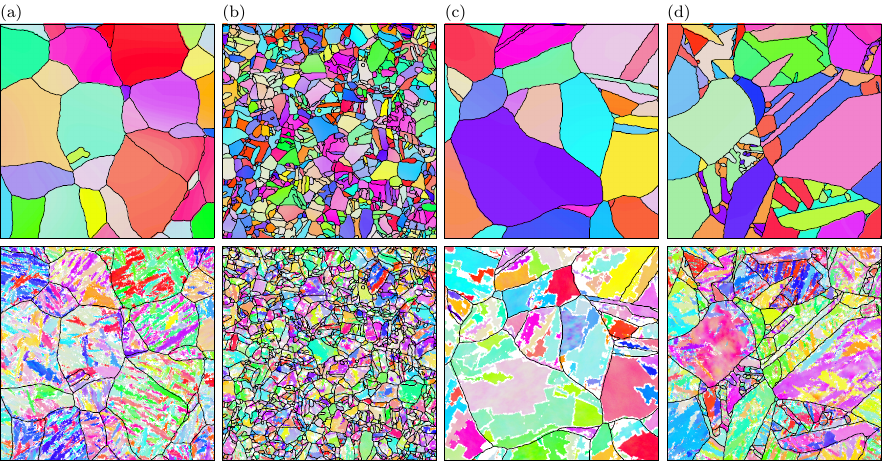}
  \caption{Four simulated maps of the suite, the parents above and the children as measured below.
    All sections have $420\times420$ pixels.
    \emph{(a)}~Nearly no twins, the parents turn by $3^{\circ}$.
    \emph{(b)}~Small parent families, twins on $45\,\%$ of the area.
    \emph{(c)}~Coarse blocks, few of them in each parent, and few twins. \emph{(d)}~Large families with twins on $48\,\%$ of the
    area and fine blocks. Colours and lines as in \cref{fig:simulationSteps}.}
  \label{fig:simulationRange}
\end{figure}

\paragraph{A range of possible microstructures}
Copies of the measured pairs would repeat their peculiarities. We
therefore draw every map from a wide range of possible
microstructures (\cref{fig:simulationRange}). $38$ properties vary at once and
independently, such as the size of the families, the area in twins, the turn of the parents, the size and
shape of the blocks and the strength of variant selection. The ranges span the microstructures of
five measured pairs and are about a
quarter wider. A few are wider still on purpose, among them the area in twins and the turn of the parents. The orientation
relationship lies between two of the measured ones. A drawn map stays in the
suite only if descriptors of its microstructure, such as the size and shape of the child grains and the scatter of their orientations, lie
close enough to the range of the measured
pairs (\ref{app:simulation}). This is decided before any reconstruction runs, so no score
influences which maps are accepted. The suite has $200$ maps.
By area in twins we mean the area outside the largest orientation of each family, twins of twins included.

\section{Discussion}
\label{sec:discussion}

\subsection{Reconstructing a child map}
\label{sec:remains}
\label{sec:twinsDiscussion}

With a child map alone, the orientation relationship is not known, and neither are the size of the parent grains and their twins.
We suggest the following order.

\paragraph{The orientation relationship}
Everything else rests on it. An estimate from the child grains, improved by a first reconstruction (\ref{app:or}),
usually serves as well as the measured relationship. The mean scores of the neighbour energy change by less than half a point.
The estimate from the child grains can fail, however. It did so on two early in situ frames, by more than
$20^{\circ}$, and on all six cobalt maps, by more than $6^{\circ}$. The reconstruction itself does not
show such a failure. On the two frames almost every family was wrong, even where the support \eqref{eq:support} is high. What shows it is the distance
to the ideal relationship. It was at least $19^{\circ}$ from Kurdjumov--Sachs on the two frames and at most $4^{\circ}$ on all other
steel maps. If the estimate is far off, one should start from the ideal relationship. On cobalt it hardly changes the scores, and on the AerMet
frame a first reconstruction improved it to within $1.2^{\circ}$ of the measured one.

\begin{figure}[!htb]
  \centering
  \includegraphics[width=\linewidth]{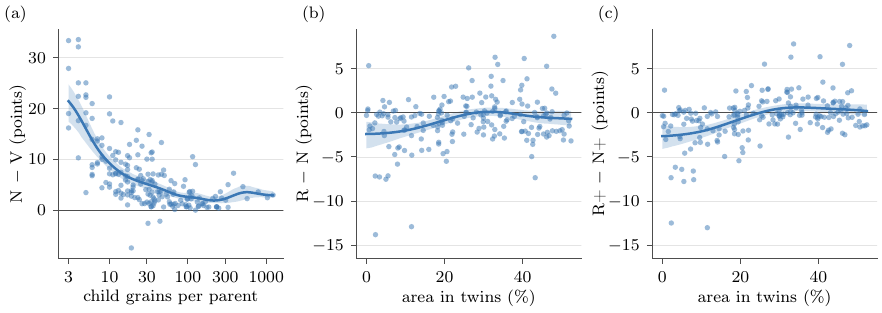}
  \caption{Differences between the methods on the $200$ simulated maps, one point per map, with a
    local mean and its $95\,\%$ band. The area in twins includes twins of twins. \emph{(a)}~N against V. \emph{(b)}~R against N. \emph{(c)}~The same after the pixel step.
    We chose the groups of these maps in \cref{tab:summary} after seeing the scores.}
  \label{fig:simulationScores}
\end{figure}

\paragraph{A first reconstruction}
We would start with the neighbour energy. It is fast. On six maps with $9000$ to
$53\,000$ child grains it took $3$ to $23\,\mathrm{s}$ on one processor core after the
segmentation. The pixel step takes longer, up to a few minutes.
It led V on $197$ of the $200$ simulated maps, most clearly where a parent has few child grains (\cref{fig:simulationScores}a).
Against a hidden retained parent it scored highest
on seven of eight materials, though often by only about a point (\cref{tab:summary}).
Where the two energies differed most, on the vessel steel, on 17-4~PH steel and on Zr--7Nb, a map we left out of the benchmark
(\ref{sec:hiddenData}), the region energy fell behind. The first reconstruction also shows how large and how twinned the parent grains are.

\paragraph{The pixel step}
We would add it where the parent phase forms annealing twins. On the measured
pairs and frames this step mattered more than the choice between the
energies. For both refined methods, twins of the right parent make up most of the error (\cref{tab:summary}). A narrow twin band can
be a single child grain of the shared packet, which fits host and twin equally well. Its straight sides along the trace do not help, since they are common among child grains of the shared packet (\cref{sec:direction}).
The step can even remove a band that was right. On the map of \cref{fig:methodsCcb} the region energy finds one that is almost a single child grain, and the
pixel step turns it into the host, although the score of the whole map rises.
Where host and twin both fit, their boundary remains an inference. We advise
giving the twin fraction for both energies. The true one need not lie between them, since they share most of their
twin errors (\cref{sec:trust}). Mostly both are too low (\cref{tab:twins}).

\paragraph{When to try the region energy}
The neighbour energy follows a parent orientation that turns gradually, as
in deformed austenite. The region energy allows one orientation per region, so a grain that turns by more than
the misfit it tolerates fits badly or is split. On the simulated maps this made no clear
difference to the scores. The turn itself has to be read from the
parent field, since grain means average it away. Whether the lattice turned
before the transformation or during it, the child map alone does not tell.

Apart from such a turn, it matters how twinned the parents are (\cref{fig:simulationScores}b,c), above all where they have few child grains.
On the simulated maps with fewer than $15$ child grains per parent and twins on less than $10\,\%$ of the area ($8$ maps), the region energy finds
twins that are not there, and N+ led R+ by eight points. With twins on more than $30\,\%$ ($29$ maps) R+ led by two.
With more child grains per parent N+ led by less than a point on average.
On the measured pairs N+ and R+ cannot be told apart on parents with fewer than $16$ child grains. The region energy
fell behind on 300M Test2, whose parent grains are the smallest in map steps, since it merges parents whose boundary costs more than
the misfit (\ref{app:parameters}).
A first reconstruction shows the area in twins only roughly and mostly too small (\cref{tab:twins}), so we give no limit for the choice.
We would stay with the neighbour energy where it finds few twins, and run R+ beside N+ where it finds many or where single twins matter.

\subsection{Where a reconstruction can be trusted}
\label{sec:trust}

Without a measured parent, only the child map can show where a reconstruction is right. We take the three questions
of the introduction in turn. For the first two, \cref{tab:trust} tests the neighbour energy on the maps with a known parent. The limits of the classes were not
tuned.

\begin{table}[!htb]
  \centering
  \small
  \caption{What the child map tells about the parent found with the neighbour energy: share of the area in each class and
    share of the class that is right (\%), means over the maps. The lead is the support of the chosen candidate minus that
    of its best twin, on the area with the right family. Where no candidate lies within $5^{\circ}$ of a twin, the support of the best twin is $0$. In a comparison of a right pixel with a wrong one, the right one wins if its
    value is the larger one, so chance gives $50\,\%$. The last block compares the two energies. In the remaining area one of
    them left the child grain without a parent. The classes below $0.1$ are small and vary much from map to map.}
  \label{tab:trust}
  \begin{tabular*}{.94\linewidth}{@{\extracolsep{\fill}}l*{6}{c}@{}}
    \toprule
    & \multicolumn{2}{c}{seven pairs} & \multicolumn{2}{c}{$21$ frames} & \multicolumn{2}{c}{$200$ simulated maps} \\
    \cmidrule(lr){2-3}\cmidrule(lr){4-5}\cmidrule(l){6-7}
    & area & right & area & right & area & right \\
    \midrule
    \multicolumn{7}{@{}l}{\rlap{\emph{Support $\psi$ of the parent: is the family right?}}} \\
    \quad below $0.1$ & $1.2$ & $49.5$ & $2.5$ & $83.4$ & $2.8$ & $55.1$ \\
    \quad $0.1$ to $0.3$ & $6.6$ & $84.4$ & $4.1$ & $94.8$ & $12.5$ & $87.6$ \\
    \quad $0.3$ to $0.5$ & $20.2$ & $92.8$ & $21.9$ & $98.0$ & $28.3$ & $94.0$ \\
    \quad $0.5$ and more & $71.9$ & $98.7$ & $71.5$ & $99.7$ & $56.5$ & $97.7$ \\
    \quad comparisons won by a right pixel & & $81.7$ & & $84.6$ & & $77.0$ \\
    \addlinespace
    \multicolumn{7}{@{}l}{\rlap{\emph{Lead over the best twin: is it the right member of the family?}}} \\
    \quad below $0.1$ & $2.8$ & $59.8$ & $4.2$ & $72.9$ & $4.0$ & $64.4$ \\
    \quad $0.1$ to $0.3$ & $11.0$ & $72.0$ & $9.2$ & $78.5$ & $18.3$ & $81.7$ \\
    \quad $0.3$ to $0.5$ & $24.9$ & $84.5$ & $30.6$ & $87.8$ & $33.2$ & $91.4$ \\
    \quad $0.5$ and more & $61.3$ & $92.8$ & $56.0$ & $96.5$ & $44.5$ & $95.4$ \\
    \quad comparisons won by a right pixel & & $69.2$ & & $73.7$ & & $72.6$ \\
    \addlinespace
    \multicolumn{7}{@{}l}{\rlap{\emph{Both energies: is N right within $5^{\circ}$?}}} \\
    \quad same parent & $91.2$ & $87.8$ & $92.8$ & $92.4$ & $91.1$ & $89.4$ \\
    \quad twins of each other & $6.7$ & $55.5$ & $4.7$ & $57.2$ & $5.5$ & $55.3$ \\
    \quad different families & $1.8$ & $31.6$ & $0.4$ & $28.4$ & $3.2$ & $35.8$ \\
    \bottomrule
  \end{tabular*}
\end{table}

\paragraph{The family}
The support of the chosen candidate \eqref{eq:support} is a good guide to whether host and twins together are right. Where it is at least $0.5$, the family is right on nearly the whole area, on every measured map on $97\,\%$ or more. Some simulated maps
fall below that, the lowest to $89\,\%$, which comes from
the simulated error of registration. The rest of the map
holds about three quarters of the wrong families.

\paragraph{Host or twin}
A high support does not settle this question. On the area of the pairs where it is at least $0.5$, the
orientation itself is right on only $89\,\%$. The lead over the best twin is a weak guide. A small lead does mark doubtful places.
A large one is no confirmation. On the pairs more than a third of all area on a wrong member has a lead of $0.5$ or more.
There a group of child grains agrees on the wrong twin, which the support
cannot show.

\paragraph{The boundary}
The supports belong to whole child grains and cannot place a boundary inside one. \Cref{tab:twins} shows how many
twin boundaries the reconstructions recover. Its limit of three pixels is close to the error of the registration.
R+ finds more of them than N+, but on the frames and the simulated maps it also draws more false ones. With few twins the false ones outweigh the gain.

A high orientation score does not guarantee intact parent grains either. On the $56$
simulated maps where N+ finds the parent in which the children grew on more than $95\,\%$ of the pixels, it still split about one parent domain in nine (\ref{sec:grainComparison}). A grain size should therefore be given
with its change at a second segmentation threshold.

\begin{table}[!htb]
  \centering
  \small
  \caption{Twins in the reconstructions (\%), means over the maps. A twin boundary runs between two neighbouring pixels whose
    parent orientations are twins of each other within $5^{\circ}$. It is found if the reconstruction has a twin boundary within three pixels, and a
    reconstructed one is right if the reference has one there. The area in twins is the share of the scored pixels outside the largest orientation of
    their family. The simulated maps are compared with the parents in which the children grew, so without an error of registration.}
  \label{tab:twins}
  \begin{tabular*}{.94\linewidth}{@{\extracolsep{\fill}}l*{6}{c}@{}}
    \toprule
    & reference & V & N & R & N+ & R+ \\
    \midrule
    \multicolumn{7}{@{}l}{\rlap{\emph{Share of the measured or simulated twin boundary that is found}}} \\
    \quad seven pairs & & $27.3$ & $27.7$ & $27.2$ & $32.4$ & $36.5$ \\
    \quad $21$ frames & & $22.0$ & $19.3$ & $22.4$ & $33.3$ & $36.0$ \\
    \quad $200$ simulated maps & & $46.6$ & $57.3$ & $59.8$ & $61.9$ & $68.6$ \\
    \addlinespace
    \multicolumn{7}{@{}l}{\rlap{\emph{Share of the reconstructed twin boundary that is right}}} \\
    \quad seven pairs & & $43.1$ & $56.7$ & $51.1$ & $56.0$ & $55.6$ \\
    \quad $21$ frames & & $34.8$ & $48.3$ & $44.1$ & $44.6$ & $41.3$ \\
    \quad $200$ simulated maps & & $65.7$ & $80.4$ & $71.2$ & $79.2$ & $71.8$ \\
    \addlinespace
    \multicolumn{7}{@{}l}{\rlap{\emph{Area in twins}}} \\
    \quad seven pairs & $32.1$ & $27.3$ & $26.3$ & $28.1$ & $27.2$ & $29.5$ \\
    \quad $21$ frames & $27.7$ & $24.9$ & $22.9$ & $23.3$ & $23.9$ & $24.8$ \\
    \quad $200$ simulated maps & $24.9$ & $20.2$ & $20.7$ & $22.2$ & $21.6$ & $24.4$ \\
    \bottomrule
  \end{tabular*}
\end{table}

\paragraph{Two reconstructions}
It helps little that both energies give the same parent. The share of wrong pixels is then only a little
lower than on the whole map. Where the neighbour energy chose the wrong twin, the region energy mostly has the same one. Picking the same amount of area by the supports of the neighbour energy alone does nearly as well.
Where the two differ, neither is right on much more than half of the area, so these places deserve a closer look.
For a whole map, a large area with different parents warns of a poor reconstruction, and so does a large area with a support below $0.5$, which needs one run only.

\paragraph{What we advise}
Show the support beside every parent map. Where it is above $0.5$ the family is right but for a few per cent of the area,
elsewhere it needs a look at the child grains. Where the lead over the twin is small, host and twin should be given as undecided. Even a clear
choice between them can be wrong over a whole band, and the child map does not tell where. Results that rest on single twins need
a retained or a measured parent.

The supports tell the same with an orientation relationship estimated from the child grains, unless that estimate has failed (\cref{sec:remains}).

\subsection{Published reconstructions}
\label{sec:published}

Taylor et al.\ \cite{Taylor2024InSitu,Taylor2023Data} published reconstructions of the final IB, CCB and AerMet maps
with AZtecCrystal and with the variant graph method in MTEX 5.10. \Cref{tab:published} scores them on the same
pixels as our own. All of them use the retained austenite of the map. Both energies score above both published
reconstructions on every map. The errors differ in kind.
Many of the wrong pixels of AZtecCrystal have a parent that is neither the measured one nor its twin. With the energies this is rare.

Part of the lead over MTEX 5.10 does not come from the energies. V is the variant graph method on our child grains and with
the measured orientation relationship, and it scores between MTEX 5.10 and the energies.
With a relationship estimated from the child grains (\ref{app:or}) the scores of the energies on these maps hardly change. Only
that of R on CCB rises, by more than a point.

\begin{table}[!htb]
  \centering
  \small
  \caption{Score (\%) of the published reconstructions of three final maps \cite{Taylor2023Data} beside the methods of this paper, and the share of pixels
    whose parent is neither the measured one nor its twin. Symbols as in \cref{tab:summary}.}
  \label{tab:published}
  \begin{tabular*}{.94\linewidth}{@{\extracolsep{\fill}}l*{7}{c}@{}}
    \toprule
    & \multicolumn{2}{c}{as published} & \multicolumn{5}{c}{this paper} \\
    \cmidrule(lr){2-3}\cmidrule(l){4-8}
    map & AZtecCrystal & MTEX 5.10 & V & N & R & N+ & R+ \\
    \midrule
    \multicolumn{8}{@{}l}{\rlap{\emph{Score}}} \\
    CCB & $52.8$ & $67.3$ & $79.9$ & $85.5$ & $84.9$ & $87.0$ & $87.5$ \\
    IB & $70.0$ & $80.3$ & $83.8$ & $89.9$ & $88.4$ & $90.1$ & $90.4$ \\
    AerMet & $79.7$ & $89.0$ & $89.4$ & $91.1$ & $91.8$ & $92.9$ & $93.6$ \\
    \addlinespace
    mean & $67.5$ & $78.9$ & $84.4$ & $88.9$ & $88.4$ & $90.0$ & $90.5$ \\
    \midrule
    \multicolumn{8}{@{}l}{\rlap{\emph{Neither the measured parent nor its twin}}} \\
    CCB & $28.1$ & $9.5$ & $3.8$ & $0.3$ & $0.5$ & $0.3$ & $0.5$ \\
    IB & $17.9$ & $7.3$ & $5.7$ & $1.7$ & $1.5$ & $1.7$ & $1.5$ \\
    AerMet & $8.9$ & $2.2$ & $2.3$ & $1.2$ & $1.1$ & $1.2$ & $1.1$ \\
    \bottomrule
  \end{tabular*}
\end{table}

\subsection{Relation to existing methods}
\label{sec:relations}

Several existing methods can be read as ways to lower one of the two energies, although
most of them were not derived from it.

\paragraph{The neighbour energy}
Our annealing chooses among the candidates of a child grain by their support
\eqref{eq:support}. So does the variant graph method of MTEX, with a different
agreement function and the same weight for every neighbour, whatever the
length of the common boundary. The methods differ in how often they update the
support and in how the weights of the candidates follow it.

A \emph{single vote} \cite{Niessen2022ParentGrains}, in its simplest form,
computes the support once, with equal weights for all candidates, and takes
the best candidate. This is the first step of our annealing.

\emph{Markov clustering} \cite{Hielscher2022VariantGraph} updates the support
many times. In essence, and apart from its inflation and pruning, it adds to
the weight of each candidate its support and normalises per child grain,
\begin{equation}
  \label{eq:linear}
  z_{i}^{v} \;\propto\; z_{i}^{v} + \psi_{i}^{v} .
\end{equation}
Similar iterations are known for other labelling problems \cite{LeordeanuHebert2006MAP}.
Our annealing uses $z_{i}^{v} \propto \exp(\zeta \psi_{i}^{v})$ instead, which ends at
a single candidate.

A \emph{genetic algorithm} \cite{Shimizu2026Genetic} optimises nearly the same
objective directly. Each martensite block takes one of its $24$ candidates, and the
agreement of the parent orientations is summed over all pairs of pixels across the
block boundaries, which weights neighbours by the length of their common boundary.
The agreement falls to one half at $3.5^{\circ}$ and to $0.08$ at $5^{\circ}$, where ours are
$0.61$ and $0.37$ for $\tau = 5^{\circ}$. The objective has no term for annealing twins.
With their agreement function in place of ours, and our solver and twin rule unchanged, N and N+ score $0.6$ and $0.4$ points
lower on the measured pairs.

\Cref{tab:solvers} shows how far each step lowers $E_{\mathrm N}$. Between the child grains
to which it gives a parent, the clustering covers about three quarters of the way from one vote to the
annealing.
The lowest energy is not the
highest score. With the weights of $E_{\mathrm N}$ the linear iteration
\eqref{eq:linear} scores slightly higher than the annealing, both without twin rule and parent field.

\begin{table}[htbp]
  \centering
  \small
  \caption{Existing methods as solvers of the neighbour energy: $E_{\mathrm N}$ in
    per cent of the total length of the child grain boundaries and the score of \cref{tab:summary},
    means over the seven measured pairs. All rows use the same child grains and give each
    its chosen candidate, without twin rule and parent field. Where V leaves a child grain without a parent, its boundary counts in full.}
  \label{tab:solvers}
  \begin{tabular}{@{}lcc@{}}
    \toprule
    & $E_{\mathrm N}$ & score \\
    \midrule
    one vote & $50.2$ & $80.1$ \\
    variant graph method (V) & $45.4$ & $81.1$ \\
    linear iteration \eqref{eq:linear} with the weights of $E_{\mathrm N}$ & $40.6$ & $83.4$ \\
    annealing & $40.3$ & $82.6$ \\
    \bottomrule
  \end{tabular}
\end{table}

\paragraph{The region energy}
Clustering the grain graph and fitting one orientation to every cluster
\cite{Nyyssonen2018Reconstruction,Hielscher2022VariantGraph} lowers a misfit term like that of $E_{\mathrm R}$ for
given regions, but the fit does not act back on the regions. AusRecon
\cite{Brust2021AusRecon} tests one parent orientation after another and lets a
minimum cut choose the pixels that take it, much as our expansion step does for
child grains. Closest to $E_{\mathrm R}$ is the segmentation model of
Mumford--Shah type for titanium \cite{Zaitzeff2021BetaTD}, stated on the pixels.

\paragraph{A common limit}
Without scatter, and with parent orientations much further apart than $\tau$, both
energies measure the same quantity, $E_{\mathrm N} \approx L$ and $E_{\mathrm R} = \lambda L$.
They differ in how they treat the scatter. $E_{\mathrm N}$ compares neighbours,
$E_{\mathrm R}$ compares each child grain with its whole region.

\subsection{Limits of the benchmark}
\label{sec:limitsBenchmark}

We chose the default parameters by comparing scores on five of the seven pairs, and the bound $k\ge1$ on the cobalt
maps. The $200$ simulated maps and the public steel and titanium maps were not used for this. We improved the search for the
minimum of the region energy by the energy it reaches, partly on simulated maps, and used the scores only as a check. Three of the
seven pairs show the same steel, and all have orientation relationships near Kurdjumov--Sachs. The $21$ frames
follow three transformations, and each final scan also enters a
measured pair. The cobalt and titanium maps show that both energies also run
under the Shoji--Nishiyama and Burgers relationships, but they are too few
or too special to rank the methods there. On all measured maps of the benchmark the orientation
relationship comes from the known parent. For a child map alone it has to be
estimated from the child grains, which failed on cobalt (\ref{app:or}) and on two early in situ frames, one of AerMet and one of CCB (\cref{sec:remains}).

The references have errors of their own. On the simulated maps the registration error costs both energies
almost four points, more than they differ on average. It matters most at narrow twins and small
parents (\cref{tab:maps}). The orientation scores alone cannot say
how many twin bands were missed or introduced. A hidden parent phase checks orientations
near retained grains and gives no reference for grain outlines.

The simulated maps are only as true as their model (\ref{app:simulation}). The pixel step gains less on them than on the measured maps
(\cref{tab:summary}), and they leave out parents that are strongly deformed. A measured pair with
appreciable rotation within the parent grains would test how the two energies behave there.

\section{Conclusions}
\label{sec:conclusions}

We formulated parent grain reconstruction as the minimisation of an energy and compared two such energies with the
variant graph method. The comparison on $249$ maps separates three questions. The family of a child grain is answered best. On average over the measured
and the simulated parents both energies find it more often than the variant graph method, and the support shows where
to trust it. Whether a child grain comes from the host or a twin is the main source of the remaining errors. The pixel
step reduces them, but the child map does not tell reliably where they are. Where host and twin both fit, the boundary
between them remains an inference.

Which reconstruction to use depends on what is to be measured. For the parent orientation, also where it turns within a
grain, we recommend the neighbour energy. For twin fractions and twin boundaries the pixel step should follow, and the twin fraction
should be given for both energies. Grain sizes should be given with their change at a second threshold. Conclusions that rest on single twins need a
retained or a measured parent.

\section*{Data and code availability}
The measured maps are public under the references given in \ref{app:benchmark}. The code of both energies is part of
MTEX 7.3, for MATLAB and for Python \cite{MTEX}. The $200$ simulated maps with their true parents, the program that makes them, the ranges it draws from, the scores of every map
and the scripts of the comparison are on Zenodo \cite{Hielscher2026Maps}.

\section*{Use of AI tools}
Large language models, mainly Claude (Anthropic), wrote most of the program code, ran the benchmark, proposed variants of the
energies and of their minimisation, and drafted parts of the text. The author directed this work, checked the results and the text,
and takes full responsibility for the content.

\section*{Acknowledgements}
We thank Taylor et al., Collins et al., Fidler et al., Pashangeh, Niessen et al., Nyyss\"onen et al., Knapek, Louw,
Davis et al.\ and Eo for publishing their data under CC BY 4.0.

\appendix
\crefalias{section}{appendix}
\crefalias{subsection}{subappendix}
\crefalias{subsubsection}{subsubappendix}

\section{Minimisation}
\label{app:solver}

\paragraph{The neighbour energy}
\label{sec:consensusMin}
Starting with uniform weights, mean field annealing
\cite{PetersonSoderberg1989MeanField} sets
$z_i^v\propto\exp(\zeta\,\psi_i^v)$ for all grains simultaneously.
The factor $\zeta$ doubles from $1/2$ to $64$ and stays there for
three further steps. After these eleven steps each grain takes its
candidate of largest weight. With unit weight on each chosen candidate,
\[
  E_{\mathrm N}(\vec v) =
  \sum_{i\sim j}\ell_{ij} - \tfrac12\sum_i \ell_i\,\psi_i^{v_i}.
\]
Thus at fixed neighbour choices the candidate of greatest support
minimises the contribution of its incident boundaries. A simultaneous
update need not decrease the energy. We compute agreements once,
retaining only angles below $3\tau$.

\paragraph{Regions and their orientations}
We optimise labels and orientations in turn by propose, expand and
refit (PEARL) \cite{Isack2012PEARL}. We describe the family energy
\eqref{eq:energyMod}. In \eqref{eq:energy} each family has only its host.
\begin{enumerate}[label=\arabic*.]
\item \emph{Propose.} Visit child grains in order of decreasing area.
  Skip those already explained within the free zone. For each remaining
  grain consider every host that has one of its candidates as a member
  ($5\cdot24$ possibilities for martensite). Choose the best fit to
  the grain and its neighbours. If an earlier proposal has reached the
  grain within the cap, keep this host only where it lies more than
  $7\,k\delta$, twice the misfit at the cap, from the earlier one.
  Otherwise refit it to the grains it explains.
\item \emph{Expand.} Offer the host to grains within the cap connected
  to its seed. A minimum cut \cite{Boykov2001GraphCuts} determines
  which switch. Accept the move if the energy falls.
\item \emph{Refit.} Refit each host and test proposals from the largest
  and worst fitting grains of its region. Offer a split from the worst
  fitting grain and expand the host and its twins again.
\end{enumerate}
Each refit round starts by testing joins of adjacent regions whose
hosts agree directly or as twins within the free zone. Test the closest
pairs first, each region once. Keep the better host or one fitted to
the union if the energy falls. Stop after eight rounds or a relative
decrease below $10^{-5}$. Each new scale starts from single child
grains and reuses the first proposals.

\paragraph{The scale}
Within each family, group child grains by their nearest member. A group
supports the scale estimate \eqref{eq:scale} if at least three packets
each cover at least a tenth of its area. Where the relationship has
no packets we use three variants. With fewer than five such groups
the median rests on too few parents and we keep the current scale,
$k=1$ at the start. This is so on the first frame of every experiment, on the
second and third CCB frame and, with the austenite hidden, on the first three CCB frames and the first
IB frame. An estimate below $1$ after the first minimisation also
leaves $k=1$. This is so on CCB and 300M Test2 among the pairs and on
five of the $21$ frames. Otherwise allow
two to four more passes. Stop if the change in $k$ falls below $0.03$,
the steps grow or fewer than five groups qualify. Replace an estimate outside
the bounds from earlier passes by their midpoint.

\paragraph{A last search at the final scale}
So far a child grain proposes a host only if no earlier proposal explains it. Now all child grains do. Take every possible host of a child grain that also fits one
of its neighbours within the free zone, one per $0.5^{\circ}$, and each of these hosts once more after a step
towards the child grains it reaches within the cap. Leave out those that reach more than $400$ child grains, and expand the others as before.
Then repeat the refit rounds. In place of new proposals each region now tests the possible hosts of its own child grains that lie
nearest to its present one, before this search as well as in every round. In a region of more than
$128$ child grains a sample of at most $128$, taken at equal steps through their list, suffices.

\paragraph{Optimising the member labels} For fixed hosts, $E_{\mathrm R}^{\mathrm{tw}}$ has
one label per member of a family. The pair-dependent boundary cost can give non-submodular
expansion moves. We truncate these terms \cite{Rother2005DigitalTapestry}
and accept a move only if it lowers the original energy. The
minimisation starts from the member of least cost for every grain, without
the boundary term, and runs up to four sweeps of expansion moves followed by up to $20$ sweeps
of single-grain moves \cite{Besag1986ICM}.

\paragraph{The weights of the pixel pairs} In \eqref{eq:lengthPixel} a pixel of a square grid forms pairs with the
$32$ pixels at the offsets $\pm(\Delta_{1}, \Delta_{2})$ with $\abs{\Delta_{1}},
\abs{\Delta_{2}} \le 3$ that are not multiples of a shorter one, on a hexagonal
grid with the $36$ pixels at such offsets of up to four steps. The weights $w_{xy}$ form a cut metric
\cite{Boykov2003Geodesics}. For every direction of the trace we compute them by non-negative
least squares over $720$ directions of a straight boundary. Between two child grains $i$ and $j$ they are scaled so that all pairs between
the two, at the weight $1$, add up to $\ell_{ij}$.

\paragraph{The pixel step}
Initialise each pixel with the member of its child grain. For each
member perform one expansion cut over all families
\cite{Boykov2001GraphCuts}, truncated as above. Accept the move in each family where
\eqref{eq:energyPixel} falls. Revisit a member only in families that
have changed since its last move, for at most five sweeps. Repeat
with the nearby members in $\eta_{x}$ updated. Each child
grain now contributes every member held by at least a tenth of its pixels.

\paragraph{The optional pixel step after the neighbour energy}
\label{sec:consensusPixel}
Start with the largest child grain in the largest connected set
of agreeing orientations and grow a region across the longest
common boundary first. Add a child grain if the host or one of its
twins lies within $\tau$ of its field orientation. A grain reached
by no member starts another region. Turning the field orientation
back from its member gives a local host for every child grain.
Use this host in \eqref{eq:energyPixel} with $k=1$ and the same
boundary cost $\lambda$ and pixel pairs as for the region energy.

\section{Parameters}
\label{app:parameters}

\Cref{tab:defaults} lists all parameters with their defaults, which we use on every map.

\begin{table}[!htb]
  \centering
  \small
  \caption{Default parameters. Lengths are in map steps. We estimate the
    scale $k$ of the region energy from each map \eqref{eq:scale}.}
  \label{tab:defaults}
  \begin{adjustbox}{max width=\textwidth}
  \begin{tabular}{@{}lllc@{}}
    \toprule
    parameter & controls & defined in & default \\
    \midrule
    \multicolumn{4}{@{}l}{\emph{Neighbour energy}} \\
    tolerance $\tau$ & angular scale of agreement between neighbours & \eqref{eq:consensus} & $5^{\circ}$ \\
    weight on the trace $\gamma_{\mathrm N}$ & cost of a twin boundary along the trace, relative to its length & \eqref{eq:costTwin} & $3/4$ \\
    own weight $\mu$ & weight of the chosen candidate in field smoothing & \eqref{eq:field} & $1/10$ \\
    rounds & updates of the parent field & \eqref{eq:field} & $10$ \\
    \addlinespace
    \multicolumn{4}{@{}l}{\emph{Region energy}} \\
    boundary cost $\lambda$ & cost per unit boundary length & \eqref{eq:energy} & $8$ \\
    free zone $\delta$ & misfit without penalty, at the scale $k = 1$ & \eqref{eq:loss} & $2^{\circ}$ \\
    cap $C$ & largest penalty, reached at the misfit $3.5\, k \delta$ & \eqref{eq:loss} & $6.25$ \\
    reference $s_{0}$ & median misfit up to which the scale is $k = 1$ & \eqref{eq:scale} & $1.6^{\circ}$ \\
    weight on the trace $\gamma_{\mathrm R}$ & cost of a twin boundary along the trace, relative to $\lambda$ & \eqref{eq:weight} & $1/32$ \\
    \addlinespace
    \multicolumn{4}{@{}l}{\emph{Trace of the twin plane, both energies}} \\
    tolerance $\alpha_{\mathrm t}$ & largest angle between a boundary and the trace & \eqref{eq:weight}, \eqref{eq:costTwin} & $20^{\circ}$ \\
    least inclination $\theta_{0}$ & minimum inclination of the plane to the section & \eqref{eq:weight}, \eqref{eq:costTwin} & $25^{\circ}$ \\
    \addlinespace
    \multicolumn{4}{@{}l}{\emph{Retained parent grains, both energies}} \\
    tolerance $\alpha_{\mathrm r}$ & largest angle to a candidate next to a correctly indexed isolated grain & \cref{sec:retained} & $5^{\circ}$ \\
    \addlinespace
    \multicolumn{4}{@{}l}{\emph{Optional pixel step}} \\
    radius & pixels over which the misfit is averaged & \cref{sec:pixel} & $2$ \\
    penalty $\eta$ & penalty of a pixel on a member not found nearby & \eqref{eq:energyPixel} & $0.5$ \\
    weight on the trace $\varepsilon_{\mathrm t}$ & cost of a twin boundary along the trace, relative to $\lambda$ & \eqref{eq:weightPixel} & $1/8$ \\
    scale $k$ & fixed scale of the penalty after the neighbour energy & \ref{app:solver} & $1$ \\
    \addlinespace
    \multicolumn{4}{@{}l}{\emph{Parent grains}} \\
    threshold & segmentation of the neighbour field, also after refinement & \cref{sec:consensusGrains} & $5^{\circ}$ \\
    threshold & segmentation after the region pixel step & \cref{sec:pixel} & $1^{\circ}$ \\
    largest misfit & pixel misfit allowed before closing gaps, region energy & \cref{sec:pixel} & $3.5^{\circ}$ \\
    \bottomrule
  \end{tabular}
  \end{adjustbox}
\end{table}

\paragraph{The boundary cost}
The boundary cost decides how small a parent grain can be. Joining a circular region of radius $r$ to the one around it saves the
cost $2\pi r\lambda$ of its boundary and raises the misfit term by at most $\pi r^{2} C$. A region with $r < 2\lambda/C$ is thus always joined, however well
its own orientation fits. At $\lambda = 8$ these are the regions of up to $5$ map steps in diameter, and larger ones if their misfit stays below the cap.

Where the parent grains measure only a few dozen steps a lower $\lambda$ can therefore help. On 300M Test2 $\lambda = 2.9$
raises the score of R+ by $2.0$ points. Over the simulated maps, however, a $\lambda$ lowered in proportion to the size of the parents changes the
mean scores of R and R+ by less than half a point, and we keep one value.

\paragraph{Sensitivity}
A tolerance $\tau$ of $4^{\circ}$ or $6^{\circ}$ in place of $5^{\circ}$ changes the mean scores of N and N+ on the pairs by at most $0.3$ points, and beyond this range they fall.

\section{The benchmark data}
\label{app:benchmark}

\subsection{Child grains, orientation relationship and variant graph method}
\label{app:grains}
\label{app:or}

\paragraph{Child grains}
We segment the child map into grains with a threshold of $3^{\circ}$ by the algorithm of MTEX \cite{BachmannHielscherSchaeben2011Grains} and omit single-pixel grains
in the pixel comparisons. The lengths $\ell_{ij}$ come from smoothed boundaries, the
directions $\vec t_{ij}$ from the second moments of the boundary segments.

\paragraph{Orientation relationship}
Where a child grain $i$ overlaps a parent grain of the measured orientation $g_{r}$, the rotation
$g_{i}^{-1} g_{r}$ measures $\gpc$. We average it over all such
pairs of grains, weighted by the number of shared pixels, for a hidden retained grain by the
length of the common boundary. Rotations more than $5^{\circ}$ from the ideal relationship are left out. The
frames of an in situ experiment share the relationship of its final map.
The result lies $1.9^{\circ}$ to $3.2^{\circ}$ from Kurdjumov--Sachs on the steels
and at most $0.6^{\circ}$ from Shoji--Nishiyama on cobalt and from Burgers on titanium.
Measured on one half of the parent grains and used on the other, it changes the scores of the energies by at most $0.6$ points.

For a child map alone $\gpc$ is estimated from the misorientations
between neighbouring child grains \cite{Niessen2022ParentGrains} and improved by the same average with the parents of a first reconstruction.
With this estimate the mean scores of the energies on the pairs and on the simulated maps change by at most $0.3$ points. The first estimate fails on cobalt, where the variants of the
Shoji--Nishiyama relationship all differ by the same misorientation, and on two early in situ frames
(\cref{sec:remains}). On cobalt the ideal relationship hardly changes the scores of V and N.

\paragraph{Variant graph method}
We set both threshold and tolerance to $2.5^{\circ}$ and include similar variants. A child grain whose best candidate has a
probability below $0.5$ stays without a parent.

\subsection{Measured pairs and in situ frames}
\label{sec:data}

\paragraph{Measured pairs}
The grains in the austenite map of a pair are the reference domains (\cref{tab:maps}). Adjacent domains
of equal or $\Sigma 3$-related orientation form a family, which here also contains twins of twins. Its largest domain is the host, and the domains $\Sigma 3$-related
to it are its twins. Higher-order twins can fall outside these five orientations.
We register the pairs by thermal grooves and the contrast of the child map, those of 300M by their retained austenite, which we
then remove. Because of registration errors and child grains that straddle a boundary, even the best parent for every child
grain would leave a part of the area wrong, most of it near the boundaries (last rows of \cref{tab:maps}).
On 300M field 3 one parent grain covers $52\,\%$ of the map. Without this grain the order of the methods is the same.

\begin{table}[!htb]
  \centering
  \small
  \caption{The seven measured pairs. Sizes are in pixels. A step is one
    pixel of the child map. Registration errors are median residuals on
    blocks left out of the fit. 300M Test2 is only shifted by whole pixels, and field 3 holds only $0.5\,\%$ of austenite to register by. Counts and
    area fractions refer to child grains with a reference parent. Child grains per parent and the misfit to the true parent are
    area-weighted medians. IB is isothermal and CCB continuous cooling bainite, SA-540 was mapped after cooling. Interior pixels are more than four child-map
    steps from a reference boundary.}
  \label{tab:maps}
  \footnotesize\setlength{\tabcolsep}{0pt}
  \begin{tabular*}{\linewidth}{@{\extracolsep{\fill}}l*{7}{c}@{}}
    \toprule
    & IB & SA-540 & AerMet & CCB & \multicolumn{3}{c}{300M} \\
    \cmidrule(l){6-8}
    & & & & & Test1 & Test2 & field 3 \\
    \midrule
    product & bainite & martensite & martensite & bainite & bcc & bcc & bcc \\
    hot map & $500^{\circ}$C & $940^{\circ}$C & $236^{\circ}$C & $496^{\circ}$C & $900^{\circ}$C & $920^{\circ}$C & $900^{\circ}$C \\
    \quad size & $667 \times 501$ & $349 \times 349$ & $1000 \times 750$ & $1000 \times 749$ & $714 \times 714$ & $349 \times 349$ & $699 \times 699$ \\
    \quad step ($\mu$m) & $0.3$ & $1$ & $0.2$ & $0.15$ & $0.7$ & $2$ & $1$ \\
    child map & room temp. & cooled & $111.8^{\circ}$C & $415^{\circ}$C & $50^{\circ}$C & $400^{\circ}$C & $50^{\circ}$C \\
    \quad size & $667 \times 501$ & $1166 \times 1166$ & $1000 \times 750$ & $1000 \times 749$ & $714 \times 714$ & $349 \times 349$ & $699 \times 699$ \\
    \quad step ($\mu$m) & $0.3$ & $0.3$ & $0.2$ & $0.15$ & $0.7$ & $2$ & $1$ \\
    six earlier frames, from & $400^{\circ}$C & -- & $234^{\circ}$C & $472^{\circ}$C & -- & -- & -- \\
    \quad to & $400^{\circ}$C & -- & $163.9^{\circ}$C & $418^{\circ}$C & -- & -- & -- \\
    registration (steps) & $1.6$ & $1.8$ & $2.0$ & $1.9$ & $1.9$ & shift & $3.6$ \\
    \midrule
    true families & $35$ & $951$ & $97$ & $47$ & $29$ & $245$ & $53$ \\
    true domains & $142$ & $2204$ & $451$ & $146$ & $172$ & $619$ & $164$ \\
    \midrule
    child grains & $3742$ & $19\,186$ & $11\,218$ & $980$ & $13\,034$ & $8281$ & $17\,424$ \\
    child grains per parent & $79$ & $13$ & $83$ & $11$ & $2199$ & $66$ & $1679$ \\
    area in twins (\%) & $21.1$ & $23.7$ & $23.0$ & $25.2$ & $30.5$ & $25.9$ & $23.3$ \\
    outside host, twins (\%) & $9.5$ & $5.0$ & $5.4$ & $6.6$ & $8.0$ & $10.2$ & $2.9$ \\
    median misfit & $1.91^{\circ}$ & $2.11^{\circ}$ & $1.84^{\circ}$ & $1.44^{\circ}$ & $1.86^{\circ}$ & $1.59^{\circ}$ & $2.11^{\circ}$ \\
    \midrule
    \multicolumn{8}{@{}l}{lost by one label per child grain (\%), all pixels / interior pixels} \\
    \quad all area & $5.7$ / $1.1$ & $14.9$ / $2.9$ & $5.9$ / $0.8$ & $9.1$ / $4.6$ & $5.1$ / $1.5$ & $9.2$ / $0.2$ & $3.4$ / $0.3$ \\
    \quad twin domains & $14.0$ / $4.5$ & $24.3$ / $7.3$ & $11.0$ / $2.0$ & $16.6$ / $10.0$ & $8.9$ / $3.9$ & $14.2$ / $1.2$ & $6.1$ / $0.6$ \\
    \bottomrule
  \end{tabular*}
\end{table}

\paragraph{In situ frames}
\label{sec:framesData}
From each experiment of Taylor et al.\ \cite{Taylor2023Data} we use
the final map and six frames before it (\cref{tab:maps}), for IB the maps 31 to 36.
N scores above V on all but the first AerMet frame, which is still almost entirely austenite.

\paragraph{Boundaries and parent grains}
\label{sec:grainComparison}
On the simulated maps we compare with the parents in which the children grew and join neighbouring pixels within
$5^{\circ}$. A reference domain of at least $50$ pixels counts as split if two grains each
cover at least $10$ pixels and $10\,\%$ of it.
On average V splits $29\,\%$ of the domains, N+ $14\,\%$ and R+ $16\,\%$, and on the $56$ maps where N+ finds the parent on more than $95\,\%$ of the pixels, N+ splits $11\,\%$.

\subsection{Hidden retained parent}
\label{sec:hiddenData}

\begin{table}[!htb]
  \centering
  \small
  \setlength{\tabcolsep}{4pt}
  \caption{The public maps with a hidden retained parent. Ranges are over the maps of a
    material. The retained parent phase is given in percent of the pixels of the map, the last
    column is the percentage of the child pixels with a reference.}
  \label{tab:publicMaps}
  \begin{adjustbox}{max width=\textwidth}
  \begin{tabular}{@{}llcccccc@{}}
    \toprule
    & & & size & step & retained & child & with \\
    \multicolumn{2}{@{}l}{material} & maps & ($\mu\mathrm{m}^2$) & ($\mu\mathrm{m}$) & parent & grains & reference \\
    \midrule
    \multicolumn{8}{@{}l}{\emph{Steels, fcc to bcc}} \\
    vessel steel & low-alloy, sample Q\_1 \cite{Fidler2026Vessel,Fidler2026Data}
      & $1$ & $125\times125$ & $0.1$ & $2.6$ & $9012$ & $77$ \\
    bainite & $200\,\mathrm{s}$ at $350\,^{\circ}\mathrm{C}$ \cite{Pashangeh2020Bainite,Pashangeh2019Data}
      & $1$ & $44\times44$ & $0.05$ & $9.3$ & $3928$ & $95$ \\
    C75 & quenched, three sections \cite{Nyyssonen2026Shape,Niessen2025Data}
      & $9$ & $376\times282$ & $0.18$ & $0.5$--$0.7$ & $119\,000$--$143\,000$ & $10$--$14$ \\
    1C & composition not stated \cite{Nyyssonen2023Data}
      & $3$ & $276\times207$ & $0.15$ & $1.3$--$1.4$ & $78\,000$--$82\,000$ & $37$--$38$ \\
    17-4~PH & powder bed fusion \cite{Lee2025PH,Eo2026Data}
      & $2$ & $200\times600$ & $0.2$ & $4.3$, $7.4$ & $49\,000$, $51\,000$ & $48$, $52$ \\
    Q\&P & quenched, partitioned \cite{ArcelorData}
      & $1$ & $38\times29$ & $0.05$ & $12$ & $2499$ & $92$ \\
    \addlinespace
    \multicolumn{8}{@{}l}{\emph{Cobalt, fcc to hcp, and titanium alloy, bcc to hcp}} \\
    cobalt & $600$ to $1100\,^{\circ}\mathrm{C}$ \cite{Knapek2024Cobalt,Knapek2024Data}
      & $6$ & $400\times400$ & $0.4$ & $8$--$13$ & $1200$--$6200$ & $74$--$96$ \\
    Ti--6Al--4V & powder bed fusion \cite{Louw2025Ti,Louw2023Data}
      & $1$ & $530\times397$ & $0.5$ & $2.9$ & $16\,525$ & $75$ \\
    \bottomrule
  \end{tabular}
  \end{adjustbox}
\end{table}

We use the twin rule on steel and cobalt, but not on titanium, which therefore has no pixel step.
On bainite, 17-4~PH and Q\&P steel pixels with a confidence index below $0.1$ count as not indexed. The
cobalt maps were cleaned up before publication.

On the vessel and the 17-4~PH steel R falls behind where few child grains share a reference.
On 17-4~PH little more than half of the contacts between retained and child grains fit the orientation relationship.
The Q\&P map is small, part of its bcc may be ferrite that did not form from the
retained austenite, and we added it after seeing its scores.
On cobalt every child orientation fits two parents that are twins of each other. A random choice between them would score $68\,\%$, and
N leads V through child grains that V leaves without a parent.

The retained austenite underrates the pixel step. A child grain that
touches both a parent and its twin counts as right with either, so a
correct step between the two gains nothing. On the frames, where about two thirds of the child pixels have a reference, the
step gains less by the retained austenite than by the hot map on the same pixels.

We left out public maps that cannot rank the methods. A low-alloy steel before tempering \cite{Fidler2026Tempering,Fidler2026TemperingData}, Ti--6Al--4V cooled in
situ \cite{Davis2021Colony,Davis2021Data}, a graded titanium sample \cite{Kennedy2022Data} and Zr--4Nb--2Al \cite{Strnad2026Data} show too few parents.
On two Zr--Nb maps \cite{Daniel2021Data} at most $7\,\%$ of the child pixels have a reference, on Co--Cr--Mo \cite{Waite2026Data} only $39\,\%$ of the contacts fit the orientation relationship.
C465 steel \cite{TaylorWAAMData} was scanned too coarsely, and a Ti--6Al--4V plate \cite{Byres2021Data} has equiaxed $\alpha$ grains. Of cobalt \cite{Knapek2024Data} and Ti--6Al--4V \cite{Louw2023Data} there are further maps of
the same materials. On Zr--7Nb \cite{Daniel2020Data} $44\,\%$ of the pixels are not indexed. There the region energy fails, with a score of $63\,\%$ against $97\,\%$ of the neighbour energy.

\section{The simulated maps}
\label{app:simulation}

All lengths are in pixels of the child map. The ranges of the drawn properties and the values that are the same on all maps are listed in the Zenodo record \cite{Hielscher2026Maps}.

\paragraph{Parents}
Nuclei are distributed at random in space with $(1.2/D)^3$ per unit volume, where
$D$ is the nominal diameter of a family in the section. They start at
random times and grow at one speed. A pixel belongs to the grain that reaches it
first. A smooth random field displaces the boundaries. The
orientations of the grains are uniformly random, except for a few grains that lie close to a neighbour.

The number of accidents in a grain is Poisson distributed. Its mean sets the area in twins and drops from one generation of twins to the next. Each accident
picks one of the four $\{111\}$ planes, a distance from the nucleus and a patch
of the plane. A pixel is twinned if the ray from the nucleus to it crosses the
patch. Often a second accident closes the twin after a log-normal thickness. Most of these
lamellae extend from inside the grain to its boundary, the others
are bounded by a disc. Where a twin would meet a twin on another
plane of the same host inside the grain, the accident may be dropped. In the Potts model
a coherent twin boundary costs least and an incoherent one less than a general boundary.

\paragraph{Children}
A nucleus is an untransformed pixel, chosen with a rate that is $1$ in the interior and
higher at parent boundaries and beside blocks. Its block extends along the trace of the habit
plane, a $\{111\}$ plane turned towards the Bain axis of the variant, with a random deviation of
the trace. Two parabolic arcs bound it, whose height varies in steps, since measured
blocks have ragged outlines. The half length is log-normally distributed. The thickness grows with the
inverse sine of the angle between the habit plane and the section, up to a limit. A
block takes only untransformed pixels of its own parent that are connected to its nucleus. The transformation ends
when only the share of film is left. Blocks a few pixels thick grow on a grid that is three times finer.

The probability of variant $v$ for a new block in parent $p$ is proportional to a product
of factors. The first is a log-normal weight of the variant and of its packet, drawn
once per parent. Beside a block, a second factor favours its variant, its low-angle partner in the
packet, its packet or its Bain group, whichever applies first. At a twin boundary, the
variants of the packet on the common $\{111\}$ plane receive the factor for the shared plane, squared if the child across the
boundary belongs to this packet as well, and only its square root if that child belongs to
another one. Across any parent boundary, a variant close to the orientation of the child on the other side receives the factor for alignment.

\paragraph{Orientations}
Let $g_p$ be the orientation of parent $p$ and $c_p^v$ that of its variant $v$, so that
$g_p$ is a candidate \eqref{eq:candidates} of $c_p^v$. We write $\exp(\vec u)$ for the rotation by the angle
$\norm{\vec u}$ about the axis $\vec u$. The orientation measured at pixel $x$ in block $b$ is
\begin{equation}
  \label{eq:simOrientation}
  g(x) = \exp\bigl(\vec u^{\mathrm{turn}}(x)\bigr) \exp\bigl(\vec u^{\mathrm{par}}(x)\bigr)\,
  c_b \exp\bigl(\vec u^{\mathrm{dev}}_b\bigr)
  \exp\bigl(\vec u^{\mathrm{in}}(x)\bigr) \exp\bigl(\vec u^{\mathrm{px}}(x)\bigr).
\end{equation}
Here $c_b$ is $c_p^v$ with three deviations that are common to many blocks, one per packet of a parent, one per variant of a parent and one per variant of the whole map. The deviation of the block itself is
$\vec u^{\mathrm{dev}}_b = q\,\vec u^{\mathrm{dev}}_{b'} + \sqrt{1-q^2}\;\vec u^{\mathrm{new}}_b$,
where $\vec u^{\mathrm{new}}_b$ is normally distributed and $q$ is the share that $b$ inherits from the block $b'$ at which it
nucleated, with $\vec u^{\mathrm{dev}}_{b'}$ the deviation of $b'$ from $c_b$. It inherits only from a block of its own variant or, across a parent boundary, from one of similar orientation.
The field $\vec u^{\mathrm{in}}$ is a Gaussian random field with
fluctuations on all lengths up to the given one, elongated along the block and of a strength that
differs between blocks. The field $\vec u^{\mathrm{par}}$ is
smooth and crosses parent boundaries, and $\vec u^{\mathrm{px}}$ is
independent noise. The turn $\vec u^{\mathrm{turn}}$ has one random axis per family. Its angle
varies smoothly and stays within the drawn one on $90\,\%$ of a family of diameter $D$, in smaller families within proportionally less.
The reference orientation $\exp(\vec u^{\mathrm{turn}}(x))\,g_p$ turns with it.

The deviations can lean away from a twin. For each variant there is a direction in which a small rotation brings
the child closer to the variants of the twin that shares its $\{111\}$ plane. With a lean of
$\kappa$, the component of $\vec u^{\mathrm{new}}_b$ and $\vec u^{\mathrm{in}}$ along this direction is shortened by $1-\kappa$ and the
opposite one stretched by $1+\kappa$.

\paragraph{Measurement}
A pixel shows the orientation at a point beside its centre, at a normally distributed
distance. Films are not indexed, nor are further pixels next to films and block boundaries, in patches, until
the given share is reached. The error of registration is a smooth displacement field. The children grow in the
displaced parents, and the reference map stays in place.

\paragraph{Ranges}
The ranges come from the measured microstructures of IB, SA-540, AerMet, CCB and 300M Test2. For each of these pairs
an evolution strategy \cite{Hansen2001CMA} found the parameters with which the child map resembles the measured one in descriptors such as the size and shape of
the child grains, the pairing of variants, the shared variants at twin boundaries and the scatter of the orientations. The parameters of the parents
were found in the same way from the twins and families in the hot maps of IB, CCB and AerMet. No reconstruction enters. We widened the resulting ranges by about a quarter.

\paragraph{Suite}
Each map is one point of a scrambled Sobol sequence \cite{Sobol1967Points}, which fills all ranges evenly. Its orientation
relationship lies at a random point between two of the five measured ones.
For the test of plausibility we widen the range of each descriptor over the five pairs by a third of its length on
both sides and add up how far a map lies outside. The turn of the parents, wider than measured on purpose, does not count. A map may lie outside by as much as
the median of the five pairs, each held against the other four. $219$ draws gave the $200$ maps.

\paragraph{Scores}
On the $13$ maps with less than $10\,\%$ of twins and fewer than $25$ child grains per parent, R assigns a twin of the true parent to about $1.4$ times as many pixels as N.
Against the parent in which each child grew every method scores higher, V $81.8\,\%$, N+ $89.9\,\%$ and R+ $89.4\,\%$, and their order is the same.

\paragraph{Limits}
The children grow in the plane of the map, not in space. Stress, parents deformed beyond the smooth turn, wrongly
indexed pixels and an indexed retained parent phase are not simulated.
The ranges of two properties, the lean and the raggedness of the block outlines, are wider than the measured pairs ask for. We widened them after seeing that both raise
the gain of the pixel step, which is smaller on the simulated than on the measured maps. No other choice for the suite rests on scores.

\Needspace{10\baselineskip}
\section{Nomenclature}
\label{app:nomenclature}

{\small
\begin{longtable}{@{}p{0.24\textwidth}p{0.70\textwidth}@{}}
  \toprule
  symbol & meaning \\
  \midrule
  \endfirsthead
  \toprule
  symbol & meaning \\
  \midrule
  \endhead
  $g$, $\gpc$ & crystal-to-specimen orientation and parent-to-child crystal rotation \\
  $S_v\in\mathcal S_{\mathrm c}$ & rotational symmetry of the child crystal \\
  $\omega(g,g')$ & misorientation angle up to parent symmetry \\
  $i,j=1,\ldots,n_{\mathrm c}$ & child grains, with $i\sim j$ denoting neighbours \\
  $g_i$, $a_i$, $g_i^v$ & child orientation, area in pixels and parent candidates \eqref{eq:candidates} \\
  $\ell_{ij}$, $\vec t_{ij}$, $\ell_i$ & shared length, boundary direction and total shared length in map steps \\
  $v_i$, $\vec v$, $E_{\mathrm N}$ & chosen candidate index, vector of choices and neighbour energy \eqref{eq:consensus}; in $E_{\mathrm R}$ the index of the candidate nearest to the fitted orientation \\
  $\chi$, $\tau$ & agreement and its tolerance \eqref{eq:consensus} \\
  $E_{\mathrm N}^{\mathrm{tw}}$, $c_{ij}(v,w)$, $\gamma_{\mathrm N}$ & neighbour energy with twins, cost of a boundary per unit length and its value at a twin boundary along the trace \eqref{eq:consensusTwin}, \eqref{eq:costTwin} \\
  $z_i^v$, $\psi_i^v$, $\zeta$ & candidate weight, support \eqref{eq:support} and annealing factor \\
  lead over the best twin & support of the chosen candidate minus that of its best twin (\cref{tab:trust}) \\
  $\tilde g_i$, $\mu$ & parent field and weight of the chosen candidate \eqref{eq:field} \\
  $R_p$, $p=1,\ldots,n_{\mathrm p}$ & region of child grains assigned to parent or family $p$ \\
  $g_p$, $p_i$, $\vec p$ & fitted orientation of $R_p$, region of $i$ and vector of region labels \\
  $E_{\mathrm R}$, $L(\vec p)$ & region energy and length of region boundaries \eqref{eq:energy} \\
  $\lambda$ & boundary cost \eqref{eq:energy} \\
  $\omega_{\mathrm{mod}}(g,g_p)$ & smallest angle $\omega$ to a member of the family of $g_p$ \eqref{eq:angleMod} \\
  $f=f_k$, $\delta$, $C$ & misfit penalty, free angle at unit scale and cap \eqref{eq:loss} \\
  $k$, $s$, $s_0$ & scale, median misfit on well supported grains and reference misfit \eqref{eq:scale} \\
  $T_0=\Id$, $T_1,\ldots,T_{n_{\mathrm t}}$ & rotations from the host to itself and its possible twins \\
  $\vec n_m$, $\vec e_3$ & twin plane normal in crystal coordinates and section normal \\
  $\alpha_{\mathrm t}$, $\theta_0$ & trace tolerance and minimum plane inclination \\
  $E_{\mathrm R}^{\mathrm{mod}}$, $E_{\mathrm R}^{\mathrm{tw}}$ & energies for fitting families \eqref{eq:energyMod} and separating members \eqref{eq:energyTwin} \\
  $m_i$, $\vec m$, $L_{\mathrm{tw}}$ & grain member, vector of member labels and weighted boundary length \eqref{eq:energyTwin} \\
  $\gamma_{ij}(m,m')$, $\gamma_{\mathrm R}$ & boundary weight between members and its value along the trace \eqref{eq:weight} \\
  $r$, $g_r$, $a_r$ & retained parent grain, its measured orientation and area (\cref{sec:retained}) \\
  $\alpha_{\mathrm r}$ & angle within which a neighbour confirms an isolated retained grain (\cref{sec:retained}) \\
  $x$, $p_x$, $m_x$ & pixel, its family and its member \eqref{eq:energyPixel} \\
  $x\sim y$ & pixels of one family at most a few steps apart \eqref{eq:lengthPixel} \\
  $\bar\omega_x(g)$, $\eta_x(m)$, $\eta$ & mean pixel misfit, price of a member and its value for a member absent nearby \eqref{eq:energyPixel} \\
  $\varphi$, $\varepsilon_{\mathrm t}$ & angle to the trace and weight along it \eqref{eq:weightPixel} \\
  $E_{\mathrm R}^{\mathrm{px}}$, $L_{\mathrm{px}}$, $w_{xy}$ & pixel energy, weighted length and weights of the pixel pairs \eqref{eq:energyPixel}, \eqref{eq:lengthPixel} \\
    $D$, $c_p^v$, $c_b$ & simulation: nominal family diameter, orientation of variant $v$ in parent $p$ and the same in block $b$ with its shared deviations \eqref{eq:simOrientation} \\
  $\vec u$, $q$, $\kappa$ & simulation: rotation vectors \eqref{eq:simOrientation}, inherited share and lean \\
  \bottomrule
\end{longtable}
}

\bibliographystyle{elsarticle-num}
\bibliography{references}

\end{document}